\PassOptionsToPackage{pagebackref=true}{hyperref}
\documentclass[pdflatex,sn-mathphys-ay]{sn-jnl} %
\setcitestyle{round,aysep={,}}\let\cite\citep %
\usepackage{graphicx}%
\usepackage{multirow}%
\usepackage{amsmath,amssymb,amsfonts}%
\usepackage{amsthm}%
\usepackage{mathrsfs}%
\usepackage[title]{appendix}%
\usepackage{xcolor}%
\usepackage{textcomp}%
\usepackage{manyfoot}%
\usepackage{booktabs}%
\usepackage{listings}%
\usepackage{comment}%
\usepackage{tabularx}

\renewcommand*{\backref}[1]{}
\renewcommand*{\backrefalt}[4]{\ifcase #1 \else {\hypersetup{linkcolor=red}#2}\fi}

\definecolor{citeblue}{rgb}{0.21,0.49,0.74}
\definecolor{figred}{rgb}{0.75,0.22,0.17}
\hypersetup{colorlinks=true, citecolor=blue, linkcolor=red, urlcolor=blue}

\begin{document}

\title[Generative sea ice forecasting]{Generative sea ice forecasting with data-driven weather ensembles}

\author*[1,2]{\fnm{Andrew} \sur{McDonald}}\email{arm99@cam.ac.uk}

\author*[2]{\fnm{Jonathan} \sur{Smith}}\email{jonsmi@bas.ac.uk}

\author[2,3]{\fnm{J. Scott}\sur{Hosking}}\email{shosking@turing.ac.uk}

\author[2]{\fnm{Andrew}\sur{Fleming}\email{ahf@bas.ac.uk}}

\author[1]{\fnm{Richard E.}\sur{Turner}\email{ret26@cam.ac.uk}}

\affil[1]{\orgname{University of Cambridge}, \city{Cambridge}, \country{UK}}

\affil[2]{\orgname{British Antarctic Survey}, \city{Cambridge}, \country{UK}}

\affil[3]{\orgname{The Alan Turing Institute}, \city{London}, \country{UK}}


\maketitle

\begin{abstract}

Ships in polar waters plan their routes around and among sea ice features that can shift by several kilometres overnight. Yet operational high-resolution sea ice forecasts are scarce, often deterministic and mostly limited to the Arctic, leaving ships outside well-travelled waters largely in the dark. Here we present Nilas, a generative flow matching model that produces 16-member, 15-day ensemble forecasts of daily sea ice concentration at 6.25\,km resolution. Trained on two decades of satellite sea ice observations and atmospheric reanalysis, Nilas is driven at inference time by an AI weather ensemble and runs in minutes on a single GPU. Over two years of forecasts in the Barents and Weddell regions, Nilas reduces the continuous ranked probability score (CRPS) by 29--57\% relative to operational systems when verified against the satellite retrievals on which it is trained. Verified against independent ice charts in the Barents region, its CRPS is lower than that of every physics-based system. Individual ensemble members there stay sharp, retaining 88\% of the observed ice-edge length at day 10 compared with 51\% for a deterministic machine learning baseline. An early version of Nilas was used aboard the RRS \textit{Sir David Attenborough} in December 2025; routes planned retrospectively on Nilas forecasts for a key passage of that cruise would have saved up to 11 hours and 21 tonnes of fuel compared with routes planned on the latest satellite observations. Weather forcing in Nilas reduces forecast error by up to a third compared with a model trained only on ice, and the weather model used for forcing can be exchanged without retraining. Our findings underscore the wider potential for a modular approach to data-driven Earth system modelling, in which a small, specialised model draws on AI weather forecasts to predict another weather-driven component.
\end{abstract}

\section{Main}\label{sec:introduction}

Sea ice forecasting matters to a growing number of people. 
The number of ships entering Arctic waters rose by 40\% between 2013 and 2025 \cite{pame2026assr}, with growing traffic along the Northern Sea Route \cite{gunnarsson2021recent}, while tourism now brings more than 110,000 visitors to Antarctica each season \cite{iaato2026report}. Scientific operations at both poles are also set to expand ahead of the fifth International Polar Year in 2032--2033 \cite{wmo2026ipy5}.
Yet progress in medium-range (1--15 day) sea ice forecasting has lagged behind the steady advances in weather forecasting \cite{bauer2015quiet}. Physics-based ocean--sea ice models are difficult to initialise, owing to the challenges in assimilating sea ice observations \cite{posey2015improving,fritzner2019impact}, and they struggle to represent the multiscale processes that govern how ice grows, melts and drifts \cite{hunke2010seaice,zampieri2018bright,blockley2020future}. Machine learning offers another route, learning how ice behaves largely from observations. Neural networks now forecast Arctic sea ice concentration operationally up to ten days ahead \cite{palerme2024improving,palerme2025aice} and predict high-resolution ice charts \cite{kvanum2025developing}, alongside other regional models of concentration and drift \cite{fritzner2020assessment,grigoryev2022data,hoffman2023machine}, while at longer leads, data-driven models rival dynamical systems from weeks to months ahead sea ice forecasting tasks \cite{andersson2021icenet,wang2023sipnet,wang2025icemamba,yang2025antsic}. Whether physics-based or learned, however, high-resolution forecasts at daily leads remain mostly deterministic and largely confined to the Arctic \cite{williams2021nextsimf,rohrs2023barents,palerme2025aice}; in the Antarctic, mariners must rely on coarse global models. In practice, navigators may still simply plan on the most recent observations, on climatology, or on simple rules for wind-driven drift \cite{wagner2020seaice,nansen1902oceanography,thorndike1982sea}.

Weather forecasting, meanwhile, has been transformed by artificial intelligence (AI). Data-driven, machine-learned models trained on reanalysis now rival the best physics-based systems for medium-range forecasts at a small fraction of their computational cost \cite{keisler2022forecasting,lam2023graphcast,bi2023pangu,lang2024aifs,price2025gencast}, and the European Centre for Medium-Range Weather Forecasts (ECMWF) now runs an AI ensemble, AIFS-ENS, operationally \cite{lang2026aifs}. Similar progress is under way for ocean forecasting \cite{wang2024xihe,cui2025wenhai,elaouni2025glonet,holmberg2026njord} and for long emulations of the coupled ocean and sea ice \cite{dheeshjith2025samudra,duncan2026samudrace,gregory2026floenet,espinosa2026dlesym}. These advances enable a modular approach to forecasting other components of the Earth system: a specialised model of a single component can be coupled to an existing AI weather forecast, which supplies the forcing and---through its ensemble---the uncertainty in that forcing. Such a component model is cheap to train, and inherits each improvement in the weather model by which it is forced. Sea ice is a natural candidate for this approach: over the medium range, sea ice evolves largely in response to surface winds and air temperature \cite{thorndike1982sea}, which AI weather models forecast well, and the way the ice responds can be learned from more than two decades of daily satellite observations.

Sea ice forecasts must convey uncertainty and preserve key physical features to be useful to mariners and other stakeholders. The position of pack ice, drift ice, and the ice edge a few days ahead is uncertain, largely because the weather that will move it is uncertain. Thus, operational decision-making in sea ice depends on the range of possible sea ice states, not just their average. In addition, sea ice exhibits sharp edges and fine-scale features, such as large leads and polynyas, that determine where a ship can pass. Deterministic models trained to minimise squared error predict the conditional mean of the future state, which smooths these features away and shortens the ice edge \cite{bonavita2024some,ebert2025sharpness}. Generative models avoid this by drawing individual, physically realistic samples from the forecast distribution, 
as has been shown for global weather \cite{price2025gencast,alet2025fgn}, for sea ice emulators trained on model simulations \cite{finn2024generative,finn2025gensim} and for downscaling sea ice forecasts \cite{xu2024icediff}.
No system, however, yet issues daily probabilistic sea ice forecasts at high resolution that are learned from and verified against observations, driven by an AI weather ensemble, and tested against operational forecasting systems in both hemispheres.

Here we present Nilas, a generative model that turns an AI weather ensemble into a probabilistic sea ice forecast. Given today's sea ice and the surface weather, Nilas uses flow matching \cite{lipman2022flow} to sample tomorrow's sea ice concentration, and steps forward one day at a time to produce 15-day ensemble forecasts of daily concentration at 6.25\,km resolution. It learns from satellite observations and ERA5 atmospheric reanalysis \cite{hersbach2020reanalysis}, is driven at forecast time by AIFS-ENS \cite{lang2026aifs}, and produces a 16-member forecast in a few minutes on a single GPU.
We evaluate Nilas over two years of forecasts in the Barents Sea and the Weddell Sea, compared with persistence, climatology and five operational forecasting systems, and document three main findings. First, Nilas is more skilful than every operational system we compare against at every lead from 1 to 15 days when verified against the satellite retrievals on which it is trained, and has lower probabilistic error than every physics-based system when verified against independent ice charts in the Barents region. Second, the weather drives both skill and uncertainty: forcing reduces forecast error by up to a third relative to a model that sees only the ice, carries the ensemble towards calibration at longer leads, and can be exchanged for a different weather model without retraining. Third, unlike deterministic machine-learning forecasts, individual Nilas members retain most of the fine-scale structure and ice-edge length of the observations. 
Two case studies illustrate what this means in practice. In the Barents Sea, a forecast issued two days before Storm Ingunn in January 2024 captures the opening and later closing of a coastal polynya, and its ensemble spreads most where the ice edge moves. In the Weddell Sea, a retrospective study of a key passage made by the RRS \textit{Sir David Attenborough}---which carried an early prototype of Nilas---during a December 2025 cruise shows that routes planned on Nilas forecasts would have reached the Antarctic Sound up to 11 hours sooner, using up to 21 tonnes less fuel, than routes planned on the latest (persisted) satellite observations available in real-time.

\section{Nilas}

\begin{figure}
    \centering
    \includegraphics[width=\linewidth]{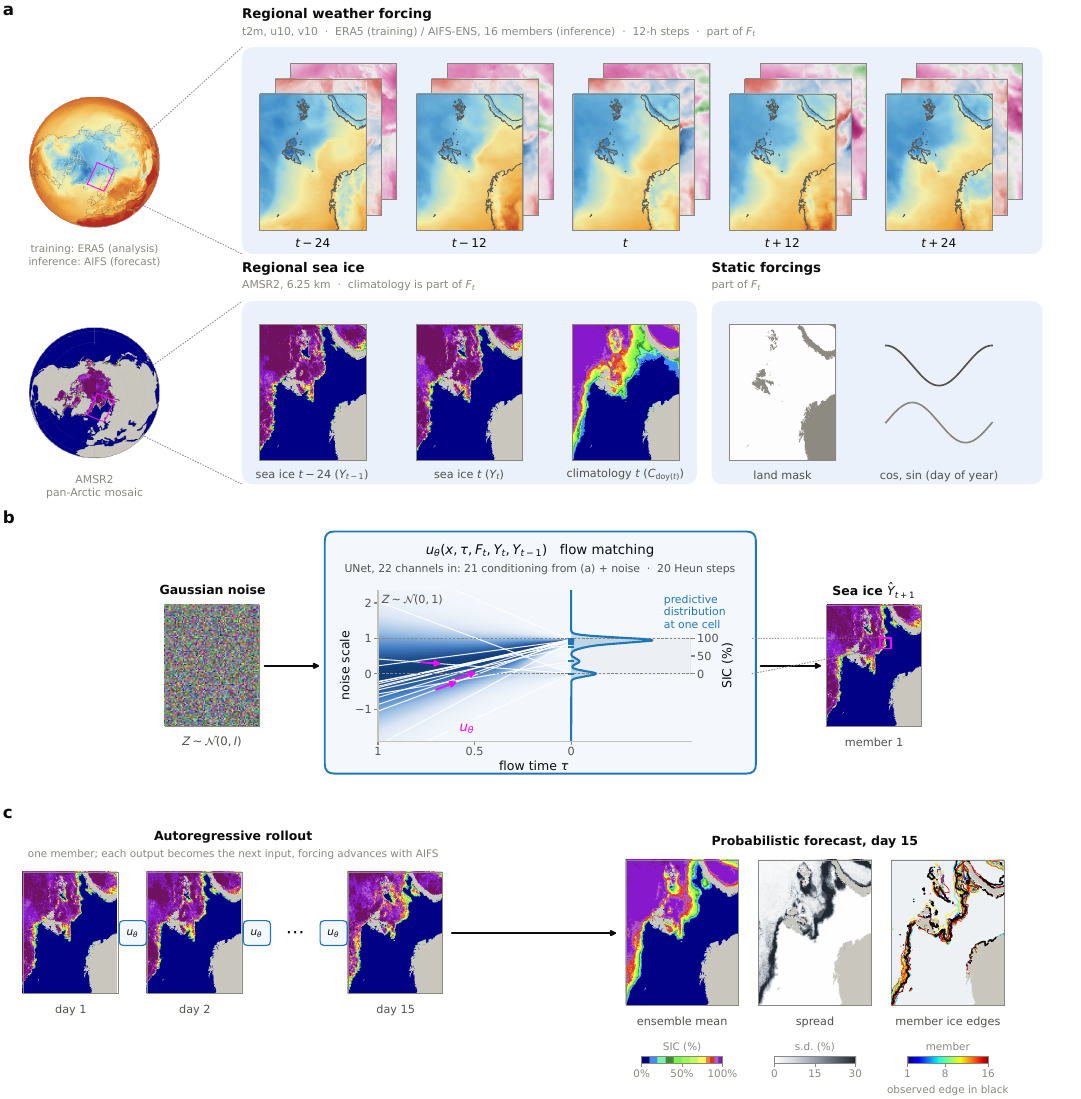}
    \caption{
An overview of Nilas. \textbf{a}, Inputs. Global 2m temperature, 10m u/v winds, and the pan-Arctic AMSR2-derived sea ice concentration mosaic are cropped to the Barents domain (magenta). Meteorological variables are from ERA5 reanalysis during training and from an AIFS-ENS forecast at inference. Static predictors include a land mask and sinusoidal embeddings of the day of year. \textbf{b}, Generative step, applied at every 24-h iteration. A flow matching model $u_{\theta}(x_{\tau}, \tau)$ maps Gaussian noise to a sea ice concentration forecast, based on the conditioning in panel a. The probability flow for a single ice-edge grid cell at approximately (77.8\textdegree N, 15.8\textdegree E) is shown in the blue box, beginning from standard Gaussian noise and ending in a bimodal predictive distribution, 0 representing open water and 1 representing pack ice. Magenta arrows denote instantaneous velocities within the flow; white lines denote integrated  paths through the flow. \textbf{c}, Autoregressive rollout. The generative step in panel b is applied repeatedly to produce a 15-day forecast, with each output becoming the next input while meteorological and static predictors advance in tandem. Shown on the right are three views of the resulting ensemble sea ice forecast, at day 15: the ensemble mean, ensemble standard deviation, and a spaghetti plot of the 15\% ice concentration contour from each ensemble member, coloured by member index, with the observed edge in black.
    }
    \label{fig:overview}
\end{figure}

Nilas is a generative model that produces 15-day regional ensemble forecasts of daily sea ice concentration at a 6.25 km spatial resolution (Figure~\ref{fig:overview}). Nilas ingests ensemble surface temperature and wind forecasts, present and past sea ice concentrations, a land mask, and sinusoidal embeddings of the time of year, using these predictors to generate a sample from the predictive distribution of future sea ice conditions. Nilas consists of a U-Net \cite{ronneberger2015u} backbone and is parameterised as a flow matching \cite{lipman2022flow} model in which samples from Gaussian noise are transformed into sea ice forecasts. Nilas is trained on ERA5 \cite{hersbach2020reanalysis} and AMSR-derived ASI sea ice concentration \cite{spreen2008amsr} from Universit\"at Bremen. At inference time, Nilas ingests weather forecasts from AIFS-ENS \cite{lang2026aifs} in place of ERA5. Nilas predicts sea ice concentration one day at a time; it generates longer forecasts through an autoregressive rollout in which forecast sea ice concentrations are fed back into the model as inputs. By sampling $m$ different ensemble weather forecasts and noise vectors as inputs, Nilas generates an $m$-member ensemble forecast of sea ice concentration. Nilas has been developed for and evaluated on two regions: the Barents region in the Arctic and the Weddell region in the Antarctic. Each region extends beyond the sea itself (Extended Data \ref{fig:domains}).

\section{Forecast evaluation}

We compare Nilas sea ice forecasts against seven baselines: persistence, climatology, IFS-ENS (ECMWF), AICE (MET Norway), neXtSIM-F (NERSC / Copernicus), RTOFS (NOAA), and Barents-2.5 (MET Norway). Persistence assumes future sea ice conditions remain the same as those present; climatology assumes sea ice conditions on a given date will be the average of conditions in years prior. IFS-ENS is the European Centre for Medium Range Weather Forecasting's global, physics-based, coupled atmosphere-ocean-sea-ice ensemble model \cite{ecmwf2024ifsens}. AICE is an operational machine learning-based deterministic sea ice forecasting model developed by MET Norway for the Barents Sea region \cite{palerme2025aice}; neXtSIM-F is a deterministic dynamical model developed by the Nansen Centre \cite{rampal2016nextsim,olason2026nextsim} and run operationally by the Copernicus Marine Service for the pan-Arctic \cite{williams2021nextsimf}; RTOFS is the US National Oceanic and Atmospheric Administration's operational global, physics-based, coupled ocean-sea-ice model; and Barents-2.5 is an operational dynamical coupled ocean-sea-ice ensemble model developed by MET Norway for the Barents Sea region \cite{rohrs2023barents}. We apply bias correction (Section~\ref{sec:baselines}) to each baseline when scoring against the Universit\"at Bremen AMSR ASI product on which Nilas is trained \cite{spreen2008amsr}, and denote bias-corrected forecasts by a superscript $^\textrm{bc}$. We score baselines as delivered (without any bias correction) when scoring against MET Norway ice charts \cite{cmems2026icecharts}.

\begin{figure}[h!]
    \centering
    \includegraphics[width=\linewidth]{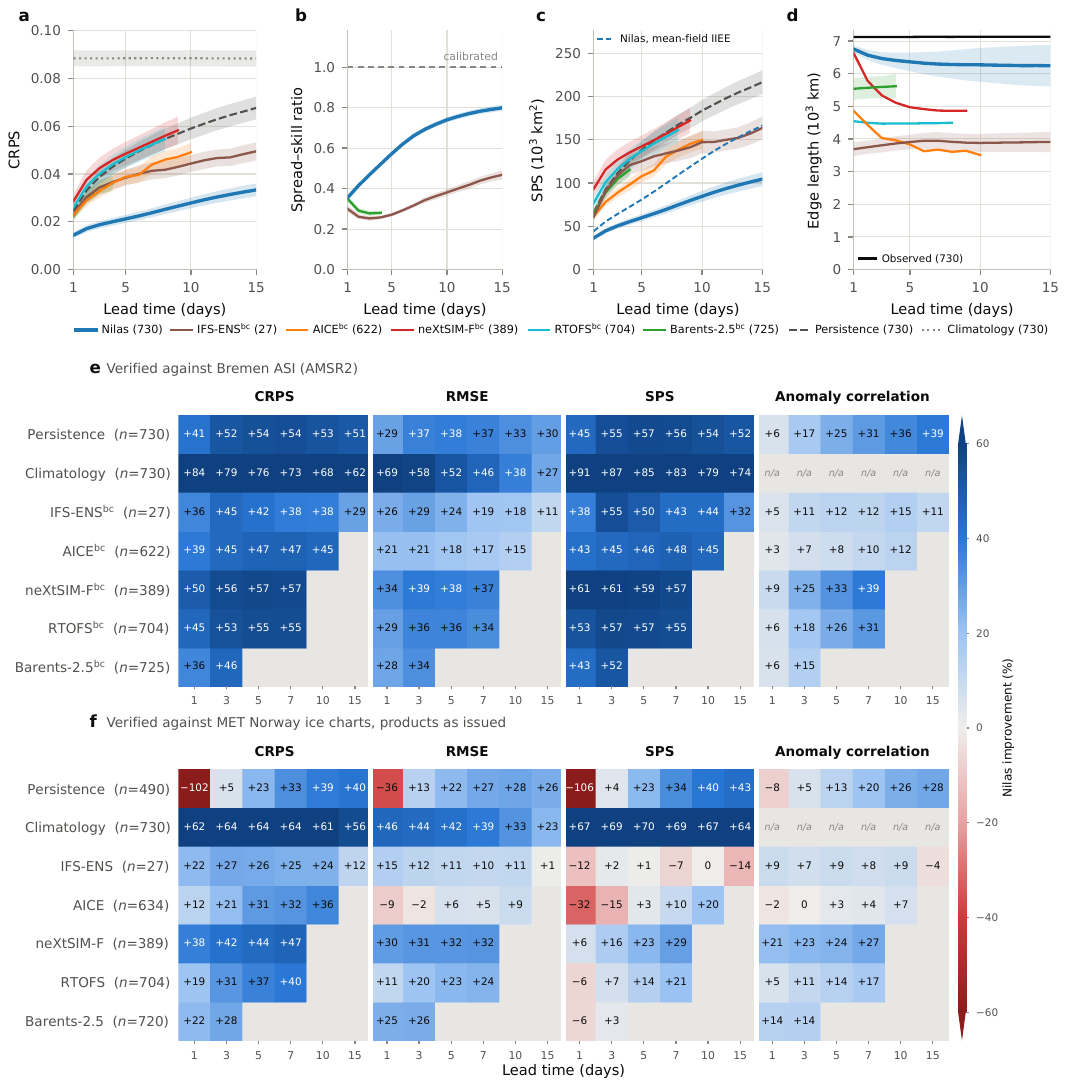}
    \caption{
Forecast skill, calibration and realism in the Barents region. \textbf{a}, Continuous ranked probability score (CRPS) against lead time for Nilas and baselines, over the test set spanning 1 January 2024 to 31 December 2025. In parentheses for each product is the number of forecasts available for this test period. Note that CRPS reduces to mean absolute error for a single-valued forecast, so persistence, climatology, AICE, neXtSIM-F, and RTOFS are comparable. \textbf{b}, Spread–skill ratio against lead time, pooled over issue dates (Methods); 1 denotes calibration. \textbf{c}, Spatial probability score (SPS, fair estimator), the area-integrated Brier score for concentration of at least 15\%. For deterministic forecasts, SPS reduces to the integrated ice edge error (IIEE). Thin dashed line represents the IIEE of Nilas's ensemble-mean field. \textbf{d}, Mean forecast ice edge length against the observed edge length. For Nilas the curve is the mean over individual ensemble members, not the edge of the ensemble-mean field; shading shows $\pm 1$ standard deviation across members. Edge length computed on products as issued, without bias correction. \textbf{e}, Percentage improvement of Nilas over each baseline, by metric and lead time. Each row is computed on the initialisation dates that Nilas and the baseline share; $n$ is given per row. Grey cells indicate invalid lead times beyond each product's horizon (Barents-2.5, 4 days; RTOFS, 8 days; neXtSIM-F, 9 days; AICE, 10 days). \textbf{f}, As e, but with every product scored as issued against MET Norway ice charts \cite{cmems2026icecharts}. Superscript $^{bc}$ throughout denotes products bias-corrected to ASI on the day before issue (IFS-ENS, AICE, neXtSIM-F, RTOFS, Barents-2.5; Methods). Shading in a-c shows $\pm$1 standard error of the mean, treating each calendar month as a sample. Anomaly correlation is undefined for climatology by construction. Climatology is omitted from c and d (its SPS is about twice every other product's; its edge is a 21-year mean contour) and appears in e and f.
    }
    \label{fig:scorecard}
\end{figure}

All dates in 2024 and 2025 are held out from model training and validation. Nilas forecasts initialised on each of these dates ($n=730$; see Section~\ref{sec:dataandpreprocessing}) form our evaluation set. Over this same time period, 27 IFS-ENS, 634 AICE (622 AICE$^\textrm{bc}$), 389 neXtSIM-F, 704 RTOFS, and 728 Barents-2.5 (725 Barents-2.5$^\textrm{bc}$) forecasts are available. Figure \ref{fig:scorecard} compares Nilas forecasts against these baselines in the Barents region. A similar scorecard for the Weddell region, where fewer baselines are available, is presented in Extended Data \ref{fig:scorecard-weddell}. In the remainder of this section, we focus our assessment on the Barents region.

Following standard protocol in the probabilistic weather forecasting literature \cite{leutbecher2008ensemble,rasp2024weatherbench2,price2025gencast}, we first assess forecast skill with the continuous ranked probability score (CRPS) \cite{matheson1976scoring,hersbach2000decomposition,gneiting2007strictly}. CRPS rewards forecasts whose distribution follows that of the target, penalising forecasts whose mean is far from the target or whose spread is miscalibrated. We also consider root mean squared error (RMSE), a popular metric but one known to reward blurring and forecast hedging \cite{keisler2022forecasting,bonavita2024some,ebert2025sharpness}. We quantify accuracy of ice edge placement with the fair spatial probability score (SPS) \cite{goessling2018sps}, the ensemble generalisation of the integrated ice edge error (IIEE) \cite{goessling2016iiee}, which reduces to the IIEE for a deterministic forecast. Finally, we quantify the forecast anomaly correlation coefficient (ACC) to measure pattern skill independent of the seasonal cycle.

Nilas outperforms every baseline at every lead time on CRPS, RMSE, SPS, and ACC when verified against ASI, as illustrated in Figure \ref{fig:scorecard} (panels a, c, e). Against persistence, CRPS is reduced by 42 to 55\%, RMSE is reduced by 29 to 38\%, SPS is reduced by 45 to 57\%, and ACC is improved by 6 to 39\%, with gains largest at 5-7 days for CRPS, RMSE, and SPS, and 15 days for ACC. Against climatology, gains are even stronger. Against bias-corrected dynamical baselines IFS-ENS, neXtSIM-F, RTOFS, and Barents-2.5, the same general pattern holds: CRPS is reduced by 29 to 57\%, RMSE is reduced by 11 to 39\%, SPS is reduced 32 to 62\%, and ACC is improved by 5 to 45\%. Against the bias-corrected data-driven, deterministic AICE forecast, improvements in RMSE (15 to 22\%) and ACC (3 to 12\%) are more moderate, with Nilas's probabilistic nature driving the largest gains in CRPS (39 to 47\%) and SPS (43 to 48\%). 
When verified against independent SAR- and optical-based ice charts, with every forecast product scored as issued without bias-correction (Figure \ref{fig:scorecard}f), Nilas exhibits lower CRPS than all dynamical baselines at all leads (12 to 48\%). It is overtaken by ice chart persistence at day 1 and 2, by AICE in RMSE and SPS at short leads, by RTOFS and Barents-2.5 in SPS at day 1, and is indistinguishable from raw IFS-ENS in SPS. When verified against ASI, the advantage over persistence holds in every calendar month and at every lead in both regions (CRPS 35–64\%, RMSE 19–45\%; Extended Data~\ref{fig:seasonal}).

A calibrated ensemble forecasting system should produce forecasts whose statistical distribution aligns with observations. Two objects commonly used to assess such calibration in the probabilistic weather forecasting literature are the spread-skill ratio (SSR) \cite{leutbecher2008ensemble,fortin2014spread} and rank histogram \cite{anderson1996method,talagrand1997evaluation,hamill2001rank}. The spread-skill ratio compares an ensemble forecast's member-to-member spread against the ensemble mean's RMSE with respect to observations; an SSR of one suggests calibration, an SSR less than one suggests ensemble underdispersion (overconfidence), and an SSR greater than one suggests ensemble overdispersion (underconfidence). A rank histogram plots the distribution of observations relative to an ensemble forecast's sorted values; a flat rank histogram in which observations slot between ensemble members uniformly at random suggests a calibrated ensemble, while a U-shaped histogram with observations frequently outside the bounds of the ensemble suggests underdispersion and an inverted U-shaped histogram with observations most frequently in the centre of the ensemble suggests overdispersion.

Nilas forecasts are underdispersed, but better dispersed than IFS-ENS and Barents-2.5, as shown in Figure \ref{fig:scorecard} (panel b) and Extended Data \ref{fig:rankhist}. 
Underdispersion is most severe at short lead times, with ensemble calibration improving at longer lead times. In the Barents region, Nilas's pooled SSR grows from 0.36 at 1 day to 0.80 at 15 days (IFS-ENS: 0.30 at 1 day to 0.47 at 15 days; Barents-2.5: 0.35 at 1 day to 0.28 at 4 days), approaching calibration as uncertainty from the weather ensemble accumulates over the rollout: without weather forcing, the generative step alone reaches only 0.49 at 15 days (Extended Data~\ref{fig:ablations}). In the Weddell region, the same story holds (Nilas: 0.47 at 1 day to 0.76 at 15 days; IFS-ENS: 0.42 at 1 day to 0.48 at 15 days).
The rank histograms at 1, 5, and 15 day lead times expand on this headline, showing that Nilas's underdispersion is close to symmetric over ice-covered cells and deeper in the marginal ice zone.
We observe that sea ice forecast spread tracks the spread of the wind forecast used to force Nilas, with highly-dispersed wind forecasts driving highly-dispersed sea ice forecasts (Extended Data~\ref{fig:wx}).

To be useful to polar mariners, a sea ice forecast must not only be skilful and calibrated, but also physically realistic. 
It must reproduce the observed structure of the marginal ice zone, with an ice edge that is sharp where on-ice winds compact the pack and diffuse where off-ice winds and waves spread it out.
One common failure mode of machine learning-based environmental forecasting systems is especially problematic in this context: smoothing and blurring \cite{ebert2025sharpness}. A sea ice forecast with an artificially smoothed marginal ice zone and blurred ice edge provides fundamentally limited guidance to forecast users who need to know where and when they may encounter ice.

We characterise forecast realism by measuring ice edge length and power spectra. Following \citet{melsom2019validation}, we define the ice edge as the 15\% contour of sea ice concentration and measure the length of this contour. Ideally, forecast edge length for a particular day will match the observed edge length for that day. Forecasts which smooth the ice edge will exhibit shorter ice edge lengths. Power spectra are computed over a land-free region using a 2D Fourier transform (Methods) and illustrate how signal energy is distributed across different spatial scales; ideally, a forecast will distribute its energy in the same manner as observations. In particular, blurry forecasts exhibit low signal power at high spatial frequencies (short spatial wavelengths) while physically realistic forecasts will match the observational signal power at high frequencies.

Nilas forecasts maintain an ice edge length (Figure \ref{fig:scorecard}d) in line with observations across all lead times. 
Nilas members keep most of the observed edge length (95\% at day 1, 88\% from day 10), whereas every other product, scored as issued, has a shorter edge: Barents-2.5 retains 78–79\%, RTOFS 63–64\%, IFS-ENS 51–56\%, AICE falls from 70\% to 51\% by day 10, and neXtSIM-F falls from 95\% to 69\% by day 9. Additive bias correction lengthens dynamical edges by imprinting the observed field, so panel d shows products as issued.
Note that we describe here the ice edge length of ensemble members, as the ensemble mean ice edge is unphysical and smooth.

Nilas forecasts also retain far more power at small spatial scales than AICE (Extended Data \ref{fig:spectra}). At every lead from 1 to 15 days, Nilas members retain 67\% to 82\% of the observed power at 12.5--25 km wavelengths, while AICE retains only 2\% at day 1, falling to 0.4\% by day 10. Nilas's own ensemble mean blurs in the same way (35\% at day 1, 4--5\% from day 5); sharpness comes from sampling individual members. This gap is visible to the naked eye (Extended Data \ref{fig:spectra}c, e). We compare against AICE to highlight the smoothing and blurring failure mode of deterministic machine-learning forecasts \cite{ebert2025sharpness}; the dynamical baselines' small-scale power is limited instead by their native resolution, which ranges from 2.5 km to 0.25\textdegree{}.

\section{Ablations}
\label{sec:ablations}

We assess the impact of three main design decisions in Extended Data \ref{fig:ablations}. The first and main finding is confirmation that forcing Nilas with surface temperature and winds from ensemble weather forecasts improves sea ice forecast skill and calibration (panels a-c). Forcing Nilas with AIFS-ENS reduces CRPS by up to 37\% (day 6) and RMSE by up to 31\% (day 5) when compared to a model trained without weather inputs. Extended Data~\ref{fig:wx} further elucidates this finding by showing that sea ice forecast CRPS closely follows the forcing wind forecast's CRPS. The second is that Nilas remains skillful when weather forecast forcings from different models are used at inference-time (panel d); CRPS and RMSE of forecasts forced with IFS-ENS \cite{ecmwf2023ifsens,ecmwf2024ifsens} are within 2\% of forecasts forced with AIFS-ENS. The third is the effect of finetuning Nilas on operational analyses from ECMWF HRES-fc0 to account for differences between ERA5 and initial conditions in AIFS-ENS (panel e, f). Finetuning marginally degrades forecast skill at all lead times in the Barents region, while in the Weddell region it slightly degrades day 1 performance (CRPS +0.9\%) and improves later leads (-3.3\% CRPS at day 15).

\section{Case Study: Storm Ingunn}

Storm Ingunn crossed the Norwegian Sea on 31 January 2024 and passed over northern Scandinavia into the Barents Sea on 1 February, undergoing explosive cyclogenesis: in ERA5, its central pressure fell by about 40 hPa in 24 hours to a minimum of 942 hPa \cite{hersbach2020reanalysis}.
Named by MET Norway ahead of its impacts to Bodø, Tromsø, and other populated areas in coastal northern Norway, Ingunn set a new Norwegian record with 10-minute mean sustained wind speeds reaching 54.4 metres per second at Kval{\o}yfjellet in S{\o}mna \cite{fagerlid2024ingunn}. Such hurricane-force winds further afield also drove significant displacement of the sea ice edge near Svalbard and Franz Josef Land, in the Barents Sea.

\begin{figure}
    \centering
    \includegraphics[width=\linewidth]{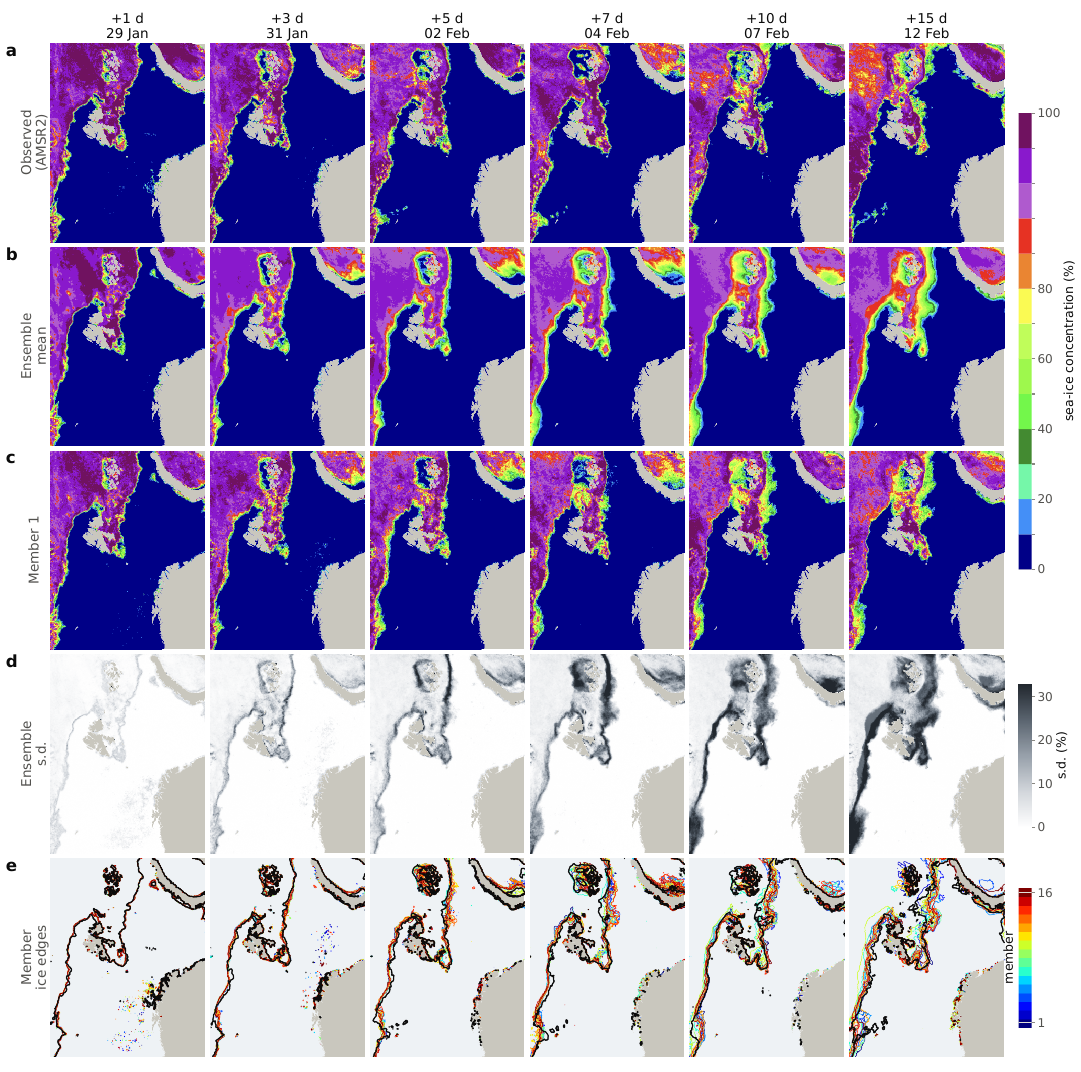}
    \caption{
A Nilas forecast for Storm Ingunn, Barents Sea, issued 29 January 2024 (AMSR2 to 28 January; forced with the AIFS-ENS run initialised at 00 UTC on 29 January). Columns show leads 1, 3, 5, 7, 10 and 15 days. \textbf{a}, Observed AMSR2-derived sea ice concentration. \textbf{b}, Nilas ensemble mean forecast. Best estimate of the conditional (predictive) mean sea ice state, but exhibits blurring along the ice edge and physically unrealistic features. \textbf{c}, Nilas ensemble member 1 forecast. A sample from the conditional (predictive) distribution of sea ice states; physically realistic with a sharp ice edge. \textbf{d}, Nilas ensemble standard deviation. Ensemble spread and forecast uncertainty grows with lead time. \textbf{e}, Nilas ensemble ice edge spaghetti plot. The 15\% ice concentration contour for each ensemble member is coloured by index, with the true 15\% contour in black. Ensemble members increasingly disperse their ice edge placement with increasing lead time but retain sharp edges.
    }
    \label{fig:ingunn}
\end{figure}

Figure \ref{fig:ingunn} presents the evolution of observed sea ice concentration in the Barents region before, during, and after Storm Ingunn (row a), along with the forecast issued on 29 January from Nilas (rows b-e). The first forecast step, valid 29 January at 12 UTC, shows tight ensemble ice edge agreement (row e) and a relatively small ensemble standard deviation (row d) across the model domain. Then, as Ingunn strikes, we see the ensemble members disperse to capture a wide range of possible ice edge displacement. Spread grows fastest after the storm passes (days 5–10), most where the edge moved (Nilas SSR 0.29 at day 1, 0.49 at day 5, 0.71 at day 10; IFS-ENS SSR 0.23 at day 1, 0.26 at day 5, 0.33 at day 10). Throughout the forecasts issued 29 January, Nilas's CRPS remains 23-46\% below that of IFS-ENS and 41-60\% below that of persistence; Nilas's RMSE remains 6-23\% below that of IFS-ENS and 29-46\% below that of persistence; and Nilas's SPS remains 16-52\% below that of IFS-ENS and 41-65\% below that of persistence. Improvements are generally largest between days 2-3 as the storm first strikes.

Three qualitative features of the forecast are visible and worth pointing out in particular. The first is the opening (31 January to 4 February) and subsequent closing (7-12 February) of a coastal polynya to the northwest of Franz Josef Land. Both the ensemble mean and the first ensemble member (rows b-c) model this development nicely. The second is the opening and closing of coastal polynyas to the east of Novaya Zemlya; again, the ensemble mean and first member (rows b-c) capture this development with surprising structure. The third is the growth of the marginal ice zone (15-85\% SIC) to the east of Svalbard late in the forecast window (7-12 February); while the ensemble mean and first ensemble member (rows b-c) slightly overrepresent this development, it is interesting to see how the ensemble ice edges (row e) have particularly wide disagreement in this region. %

\section{Case Study: Routing the RRS \textit{Sir David Attenborough}}
\label{sec:sd056}

In December 2025, the British Antarctic Survey's flagship icebreaker, the RRS \textit{Sir David Attenborough} (SDA), undertook a four-week ice trials cruise in the Weddell Sea and Antarctic Sound \cite{fielding2026sd056}. With a suite of stress and strain gauges and other instrumentation installed in the ship's hull, drivetrain, and propeller, the cruise sought to establish operational performance parameters and capabilities within the various ice conditions that the ship is expected to encounter throughout its service lifetime. An early prototype of Nilas was used on board the cruise as one among many sources of sea ice information considered by crew members in day-to-day planning.

As the first phase of the trials in the first-year drift ice of the northern Weddell Sea concluded, attention turned towards the second phase which was to take place in the pack and fast ice of Antarctic Sound, approximately 230 nautical miles to the west. The fastest and most fuel-efficient route between these points was to travel north to exit the pack ice, then to turn west and skirt just north of the band of pack ice which persisted in the Bransfield Strait at this time. However, this band of pack ice in the Bransfield Strait was known to be mobile and to respond quickly to changes in synoptic winds which could shift at any moment.

Throughout the evening of 27--28 December, a low pressure system passed to the north of the Bransfield Strait, bringing persistent southeasterly winds across the region and advecting the band to the northwest. While this was expected and accounted for by those planning the transit from the Weddell Sea to the Antarctic Sound, the magnitude of this advection was underestimated, leading the SDA into the northern edge of the Bransfield Strait pack ice band. The ship thus made a right turn from a south-south-westerly to a north-westerly heading around 17:30 UTC on 28 December, returning to open water and skirting the remaining perimeter of the band, before turning left on a south-westerly heading to cut through a low-concentration patch further along the band.

\begin{figure}
    \centering
    \includegraphics[width=\linewidth]{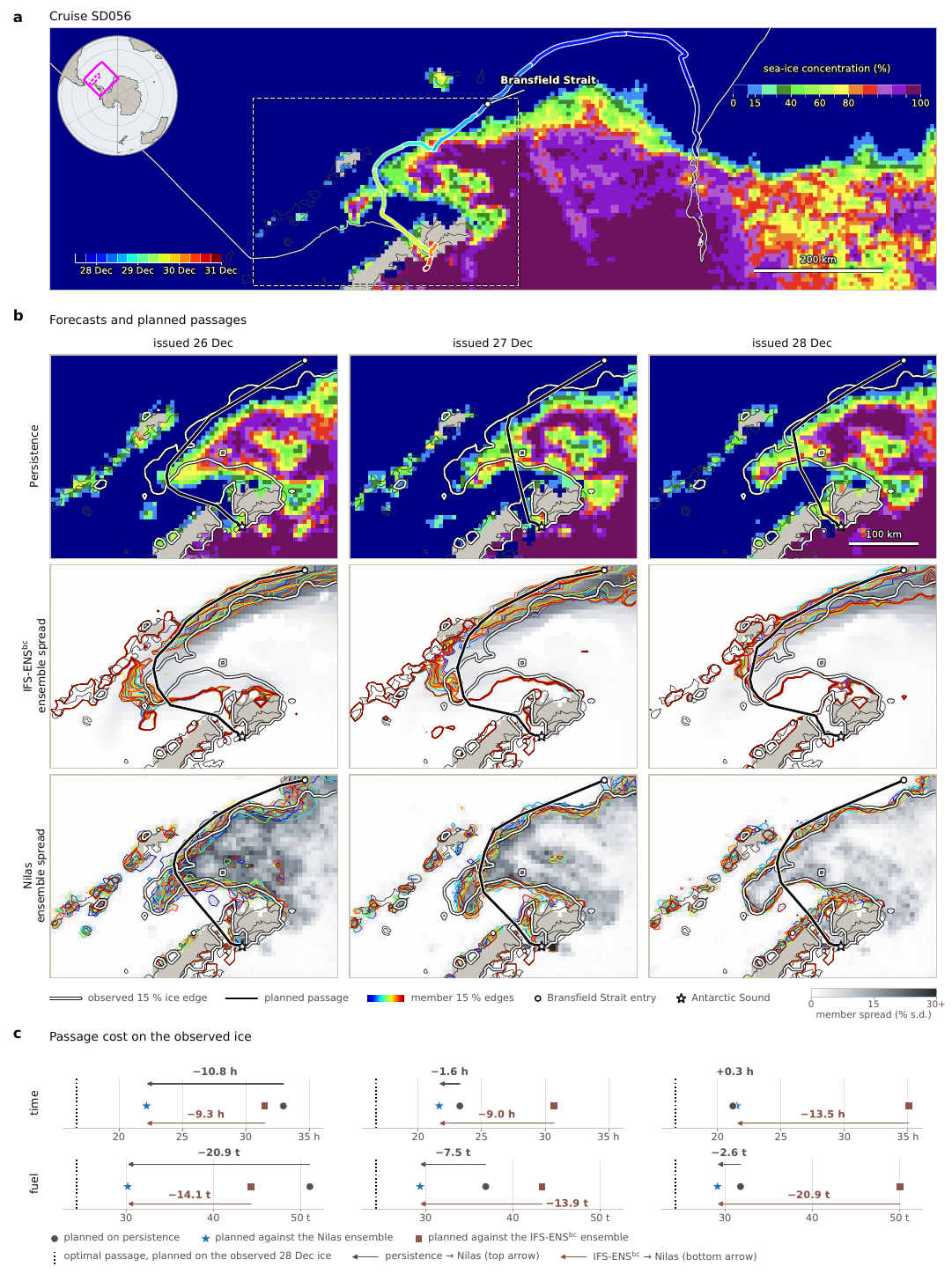}
    \caption{
A comparison of routes in the Weddell region from the RRS \textit{Sir David Attenborough}'s ice trials cruise in December 2025, planned on persistence and Nilas. %
\textbf{a}, SD056 cruise track \cite{fielding2026sd056} from 20 December 2025 to 2 January 2026 (thin white line), over AMSR2 sea ice concentration from 28 December 2025 (colour bar, \%). Transit from the Weddell Sea to the Antarctic Sound via the Bransfield Strait is coloured by date in 6-hourly segments from 27 December 12:00 to 31 December 00:00 UTC. %
Dashed box denotes the window shown in b and c for further analysis. \textbf{b}, Forecast sea ice conditions for 28 December 2025 in the Bransfield Strait region. 
Rows: persistence; IFS-ENS spread (s.d. across 50 members, grey) with each member's 15\% edge; Nilas spread with each of its 16 members' edges. Black lines: passages planned by PolarRoute on persistence, and against all members of each ensemble (Methods).
White contours represent the observed 15\% ice edge on 28 December, when the transit was made.
\textbf{c}, 
Passage time and fuel on the observed 28 December ice (grey circle: planned on persistence; blue star: against the Nilas ensemble; brown square: against the IFS-ENS ensemble; dotted line: optimum on the observed ice). Arrows give Nilas's saving over each.
    }
    \label{fig:sd056}
\end{figure}

Here, we ask retrospectively how the transit might have gone if planned on different forecasts. None of the routes compared here were sailed: we planned each with PolarRoute \cite{smith2022arxiv, smith2025jair}, using the version of Nilas evaluated in this paper rather than the onboard prototype, and estimated its time and fuel use by simulating it through the ice observed on 28 December (Section~\ref{sec:polarroute}). Figure \ref{fig:sd056} shows the forecast and observed ice conditions alongside these simulated routes, planned on Nilas, IFS-ENS and persistence forecasts issued over the three days up to and including 28 December.

Figure \ref{fig:sd056} elucidates the forecast and observed ice conditions throughout this transit and illustrates that routes planned on more accurate Nilas forecasts save fuel and time when compared against those planned on IFS-ENS and persistence forecasts initialised over the three days prior. 
Nilas ensemble-mean forecasts issued on 26, 27 and 28 December (each using AMSR2 up to the previous day; leads of 3, 2 and 1 days) have mean ice edge displacement errors (IIEE divided by edge length) for 28 December over the Bransfield Strait region of 6.8, 6.4 and 5.8 km, respectively. The equivalent errors are 13.8, 12.5 and 9.6 km for IFS-ENS and 11.8, 10.4 and 7.9 km for persistence. These reduced forecast errors translate into fuel savings: for routes planned on each forecast \cite{smith2022arxiv, smith2025jair} and sailed through the observed conditions of 28 December (Methods), switching to Nilas saves 14.1, 13.9 and 20.9 t of fuel compared with IFS-ENS, and 20.9, 7.5 and 2.6 t compared with persistence. Transit time falls by 9.3, 9.0 and 13.5 h compared with IFS-ENS, and by 10.8 and 1.6 h compared with persistence for the 26 and 27 December forecasts; the route planned on the 28 December forecast is 0.3 h slower than its persistence counterpart. The Nilas forecast issued on 28 December would be available by approximately 06:30 UTC, in time for navigation that day.

\section{Discussion}\label{sec:discussion}

While plenty of ridges remain in the rough landscape of sea ice forecasting, Nilas has opened a lead forward: a small, specialised generative model, coupled to an AI weather ensemble, can produce probabilistic sea ice forecasts that are more skilful than those of current operational systems, at a cost of minutes on a single GPU. Three findings stand out. First, the weather matters: surface winds and temperatures from the weather ensemble account for a large share of Nilas's skill, and the spread of the weather ensemble carries through into the spread of the sea ice forecast, such that the sea ice ensemble approaches calibration at the leads where weather uncertainty dominates. Second, the approach is modular: Nilas trained on reanalysis runs equally well on forecasts from two fundamentally different weather models, one physics-based and one machine-learned, without retraining. Third: the generative formulation preserves the fine-scale structure that matters for navigation and other downstream use-cases. Individual Nilas members preserve observed ice-edge length and small-scale variability, while a deterministic machine-learning baseline forecast and the Nilas ensemble mean lose most of both.

These findings underscore the wider potential for a modular approach to forecasting the Earth system with AI. A specialised model of one component, trained on observations of that component and on an atmospheric reanalysis, can draw its forcing (and the uncertainty in that forcing) from whichever weather ensemble is best at the time. Such a model can therefore inherit improvements in AI weather prediction without being retrained, and can be built, evaluated and deployed by a small team on modest hardware---training Nilas took only three to five A100-days per region. The chain also extends downstream: because each Nilas member is a physically plausible sea ice field, the ensemble can itself drive other models, as it does here for route planning. The same pattern could serve other weather-driven parts of the Earth system for which long observational records exist.

Several opportunities follow from this work, each from a present limitation: the first is better calibration  at short leads. Nilas's ensemble is under-dispersive, most strongly at one day (spread--skill ratio 0.36 in the Barents region and 0.47 in the Weddell region), although it is better dispersed than the operational ensembles we compare against. Nilas with no weather forcing is about as under-dispersive at day one as the full model (Extended Data~\ref{fig:ablations}c), suggesting that the short-lead spread deficit lies in the generative step rather than in the weather ensemble. Recent AI weather models offer direct remedies: training on the CRPS \cite{lang2026aifs,alet2025fgn}, injecting stochasticity through dropout \cite{cachay2026ucast,diaconu2026otter}, and selecting checkpoints by a proper probabilistic score. Selecting by the squared error of a single sample, as we do here, rewards low spread. Part of the apparent short-lead deficit may also reflect error in the verifying observations, which the ensemble is not designed to represent; passive microwave retrievals of the same ice differ substantially between algorithms \cite{ivanova2015intercomparison,kern2019satellite,kern2020satellite}. Representing observation uncertainty explicitly, in training and in verification, would make both the forecasts and their evaluation more honest.

The second opportunity is to learn from more and better observations. Nilas learns from, and is chiefly verified against, a single passive microwave product: AMSR-derived ASI. This product is available every day at high resolution and low latency but is known to  underestimate concentration during melt and freeze-up, and is affected by atmospheric water vapour and cloud \cite{spreen2008amsr,ivanova2015intercomparison,kern2020satellite}. Independent ice charts derived from synthetic aperture radar (SAR) already confirm much of Nilas's advantage (Fig.~\ref{fig:scorecard}f), but training on several retrievals, on ice charts or on SAR directly would reduce Nilas's dependence on any one algorithm. Nilas is trained on data from 2002 to 2022, so routine retraining as the record grows would also help it keep pace with a rapidly changing ice cover \cite{stroeve2018changing,purich2023record}. Taken further, the end-to-end approach now emerging in weather prediction, which forecasts directly from raw observations \cite{allen2025aardvark,alexe2024graphdop,lean2026global}, points towards sea ice forecasts learned directly from satellite measurements.

The third opportunity is to forecast more of what mariners and other forecast users need. Concentration is the most readily observed property of sea ice, but navigation decisions also depend on ice thickness, drift, pressure and stage of development. Forecasts of these properties could feed directly into the operational risk assessments that maritime regulations require of ships in polar waters \cite{imo2014polarcode,imo2016limitations}. A natural extension of Nilas would forecast these jointly, drawing on ocean forcing such as sea surface temperature and currents and on additional atmospheric variables such as radiation and snowfall. 

The fourth opportunity is scale, in both space and time. Nilas is regional: it has no information about ice beyond its domain boundaries, which matters most where ice enters or leaves the domain, as through the Fram Strait and the Weddell Gyre \cite{kwok2009outflow,smedsrud2017fram,kwok2017sea,vernet2019weddell}. Pan-Arctic and pan-Antarctic versions would remove this limitation, and forcing from extended-range AI weather ensembles could push the approach towards subseasonal leads \cite{zampieri2018bright,zampieri2019predictability}.

The fifth opportunity lies in the generative model itself. Flow matching with a U-Net backbone is simple and effective, but few-step generators such as consistency models \cite{song2023consistency} and CRPS-trained ensembles that sample in a single network evaluation \cite{alet2025fgn,cachay2026ucast,diaconu2026otter}, could cut inference cost further. Cheaper models would allow faster experimentation and more thorough ablation, and could run on board ships whose connection to shore is limited.

The sixth opportunity is to further test these forecasts at sea. Our routing study covers only a single passage in retrospect; real-time deployments will be essential to building confidence in Nilas. Establishing the degree to which probabilistic sea ice forecasts may improve polar operations more generally will require evaluation across many voyages and vessels, guided by close collaboration with the people who use those forecasts. With an early version of Nilas already used on board the RRS \textit{Sir David Attenborough}---and forecasts that cost just minutes to produce---that evaluation is now within reach.

Progress in sea ice forecasting has long trailed progress in weather forecasting. Nilas shows that one can now drive the other: a small generative model, trained on satellite observations and driven by an AI weather ensemble, produces more skilful probabilistic forecasts than operational systems in both hemispheres, in minutes on a single GPU. It gives mariners not one smoothed guess but a range of realistic ice conditions to plan against, up to 15 days ahead. As AI weather forecasts continue to improve, sea ice forecasts can improve with them. We hope Nilas, and the wider wave of progress in AI for sea ice prediction, will help make polar operations safer and more efficient.

\section{Methods}\label{sec:methods}

\subsection{Problem formulation}
\label{sec:formulation}

Let $Y_t \in \mathbb{R}^{H \times W}$ represent a field of sea ice concentration at time $t$ with height $H$ and width $W$. Similarly, let $F_t \in \mathbb{R}^{H \times W \times K}$ represent $K$ meteorological and other forcing fields of shape $H \times W$ valid at time $t$. Nilas models the conditional distribution $p(Y_{t+1} | F_t, Y_t, Y_{t-1})$ and generates a sea ice concentration forecast $Y_{t+1}$ at time $t+1$ by sampling from this distribution. A forecast trajectory $Y_{1:T} = (Y_1, Y_2, \dots, Y_T)$ conditional on initial sea ice concentration states $Y_0, Y_{-1}$ and forcing $F_{0:T-1}$ is then obtained by autoregressively sampling from the joint distribution
\begin{align}
\label{eq:joint}
p(Y_{1:T} | F_{0:T-1}, Y_0, Y_{-1}) = \prod_{t=0}^{T-1} p(Y_{t+1} | F_t, Y_t, Y_{t-1}).
\end{align}
This factorisation assumes $Y_{t+1}$ is conditionally independent of $Y_{<t-1}$ and of $F_{s\neq t}$ given $(F_t, Y_t, Y_{t-1})$.

In practice, each forcing tensor $F_t$ carries 19 channels: 2-metre temperature at $(-24, -12, 0, +12, +24)$ hours before and after time $t$; 10-metre u-component of winds at the same times around $t$; 10-metre v-component of winds at the same times around $t$; a land-sea-mask; a sine embedding of the day of year; a cosine embedding of the day of year; and the day-of-year climatological average of sea ice concentration over the training set for time $t$. These are used as predictors alongside the sea ice concentration states $Y_t, Y_{t-1}$ to generate the forecast $Y_{t+1}$. Nilas considers a daily forecasting task, hence $t$ increments by 24 hours from one sea ice forecast step to the next. Figure \ref{fig:overview} provides a graphical summary.

Note that in this formulation, the forcing $F_{0:T-1}$ must be available for the entire time horizon to $T-1$ when the forecast is initialised. In particular, the meteorological conditions at $(-24, -12, 0, +12, +24)$ hours before and after time $t$ in each $F_t$ must be available for all $t=0, \dots, T-1$ at initialisation time. This necessitates the use of forecast meteorological conditions at inference time; at training time, we may use meteorological conditions from reanalysis. This constraint informs our choice of $T=15$ days as the upper limit of our forecast time horizon: most operational probabilistic medium-range weather forecasts are available out to 15 days \cite{ecmwf2024ifsens}.

To obtain an ensemble forecast trajectory of $M$ members, i.e., $Y_{1:T}^{(1:M)} = (Y_{1:T}^{(1)}, Y_{1:T}^{(2)}, \dots, Y_{1:T}^{(M)})$, we repeatedly sample $Y_{1:T}^{(m)} \sim p(Y_{1:T} | F_{0:T-1}^{(m)}, Y_0, Y_{-1})$ for $m=1, 2,\dots, M$. Ensemble spread comes from two sources of stochasticity. First, each $Y_t^{(m)}$ is denoised from an independently sampled initial noise vector $Z_t^{(m)} \sim \mathcal{N}(0, I)$; we describe this process further in Section \ref{sec:architecture}. Second, each forcing $F_{0:T-1}^{(m)}$ itself consists of meteorological conditions from one member of an ensemble weather forecast. Each member therefore follows Equation \ref{eq:joint} under its own weather scenario, so ensemble spread reflects both Nilas's uncertainty given a forcing and the uncertainty in the forcing itself.

\subsection{Data and preprocessing}
\label{sec:dataandpreprocessing}

Nilas is trained on and evaluated against the 6.25 km ASI passive microwave-derived sea ice concentration product from Universit\"at Bremen. The ASI algorithm \cite{spreen2008amsr} converts brightness temperatures from the AMSR-E (2002-2011) and AMSR2 (2012-present) passive microwave radiometers into estimates of sea ice concentration. This data is provided at daily resolution on a 6.25 kilometre polar stereographic grid for both the Arctic and Antarctic. The product is available in near-real-time, publishing sea ice concentration for a given day just before 06 UTC the following day. Despite known issues with the product during the summer melt season, near coastlines, and in the presence of certain atmospheric conditions \cite{ivanova2015intercomparison,kern2019satellite,kern2020satellite}, it remains an authoritative source of low-latency, year-round, high-resolution, daily sea ice concentration information.

Meteorological conditions (2m temperature and 10m u/v winds) at train-time are derived from ERA5 \cite{hersbach2020reanalysis}, via Google's analysis-ready, cloud-optimised Zarr store \cite{carver2023arco}. Meteorological data for finetuning (Section \ref{sec:training}) and forecast initialisation are derived from operational HRES analyses (HRES-fc0) from successive IFS cycles, via WeatherBench2 \cite{rasp2024weatherbench2} and Herbie \cite{blaylock2026herbie}. AIFS-ENS (0.25\textdegree) \cite{lang2026aifs} and IFS-Ens (0.25\textdegree \,from 1 February 2024; 0.4\textdegree \,before) \cite{ecmwf2023ifsens,ecmwf2024ifsens} weather forecasts, from which meteorological fields used at inference-time are derived, come from Herbie (IFS-Ens before 1 April 2024; AIFS-ENS after 2 July 2025), Dynamical's Zarr store \cite{dynamical2026ifsens} (IFS-Ens after 1 April 2024), and a locally-run implementation of AIFS-ENS (AIFS-ENS before 2 July 2025). All weather forecasts are available in near-real-time. No AIFS-ENS forecast is available for 1 October 2024 due to corrupt initial conditions, so we score 730 of the 731 possible issue dates.

Additional network inputs described in Section \ref{sec:formulation} and shown in Figure \ref{fig:overview} are derived as follows: sea ice concentration climatology is computed from ASI over the dates of the training set; the land mask is derived from areas where the ASI product is NaN; and the sine and cosine day-of-year embeddings are manually computed with Pandas.

Nilas is configured for two domains of interest (Extended Data \ref{fig:domains}). The Barents region consists of the same spatial bounds and projection as MET Norway's Barents-2.5 model \cite{rohrs2023barents}, resampled to a 6.25 km resolution chosen to match the ASI sea ice product against which Nilas trains and is evaluated. The Weddell region was custom-defined to meet the needs of forecast users at the British Antarctic Survey; it covers the main region of operations from the Antarctic Peninsula to South Georgia and South Sandwich Islands. The Barents domain comprises $380 \times 296$ cells, of which 93,100 (82.8\%) are ocean; the Weddell domain comprises $450 \times 450$ cells, of which 169,982 (83.9\%) are ocean. It is worth noting that the projections of our two domains differ: Barents uses a Lambert conformal conic projection with standard parallel and origin at 77.5\textdegree N and central meridian 25\textdegree W, while Weddell uses an oblique stereographic projection with central meridian 45\textdegree W and true scale 66\textdegree S. Nilas is designed in such a way as to be easily applied to new domains; nothing about the model is specific to a particular spatial domain.

The sea ice, meteorological, and auxiliary data mentioned here are cropped and projected onto these two domains of interest using the \texttt{xesmf} implementation of conservative regridding \cite{zhuang2018xesmf}. Sea ice concentration was rescaled from 0-100\% to the range [0, 1]; the land mask was defined as a binary [0, 1] mask; sinusoidal embeddings were kept in their native [-1, 1] range; meteorological data were rescaled to zero mean and unit standard deviation. All fields were spatially zero-padded to a multiple of $2^4$ for simplicity in U-Net downsampling and upsampling; forecasts were then cropped back to the grid's native resolution after passing through the network.

We train Nilas on data from 1 June 2002 (the start of the AMSR-E derived ASI sea ice product) to 31 December 2022; validate the network on data from 2023; then evaluate model performance on data from 2024 and 2025. Finetuning, further described in Section \ref{sec:training}, consists of HRES-fc0 data from 2016 to 2022. Normalisation statistics for the base model are computed on ERA5 data over the 2002-2022 training set; those for the finetuned model are computed on the HRES-fc0 data from 2016-2022.

\subsection{Generative process and model architecture}
\label{sec:architecture}

Nilas parameterises the process of forecast generation as flow matching. Mathematically, our aim when generating  a probabilistic forecast is to sample from $p(Y_{t+1}\mid F_t, Y_t, Y_{t-1})$ (Section \ref{sec:formulation}). Sampling from this distribution directly is, of course, intractable. Flow matching allows us to instead sample from a standard Gaussian distribution $Z \sim \mathcal{N}(0, I)$ and to obtain $\hat{Y}_{t+1}$ by integrating a trajectory through the velocity field 
\begin{align}
\label{eq:velocity}
\frac{dx}{d\tau} = u(x, \tau, F_t, Y_t, Y_{t-1})
\end{align}
in flow time
\footnote{
Note that we maintain two notions of time in this formulation. Forecast time $t$ relates to physical time, with increments in days: $Y_t$ represents a field of sea ice concentration at day $t$, $Y_{t+1}$ at day $t+1$, and so on. Flow time $\tau$ is a purely conceptual notion of time throughout the denoising process: $\tau=1$ corresponds to the noise distribution, $\tau=0$ corresponds to the data distribution, and $0 < \tau < 1$ corresponds to partially-noised interpolants between the two.
} 
from $\tau=1$ to $\tau=0$. Here, $x \in \mathbb{R}^{H \times W}$ is a (partially noised) sea ice field at some point along this trajectory: $x = Z$ at $\tau=1$ is noise, and $x$ at $\tau=0$ is a denoised forecast. To learn $u$, we use partially-noised linear interpolants $X_{\tau}$ between noise $Z$ and an observed $Y_{t+1}$, defined by
\begin{align}
\label{eq:interpolant}
    X_{\tau} = (1-\tau)Y_{t+1} + \tau Z \qquad \tau \in [0, 1].
\end{align}
For one particular pair $(Z, Y_{t+1})$, differentiating Equation \ref{eq:interpolant} gives the velocity along the straight line between them,
\begin{align}
    \frac{d}{d\tau}\Big[(1-\tau)Y_{t+1} + \tau Z\Big] = Z - Y_{t+1}.
\end{align}
The velocity field $u$ in Equation \ref{eq:velocity} is the average of these straight-line velocities over all pairs whose lines pass through the point $x$ at flow time $\tau$:
\begin{align}
\label{eq:marginalvelocity}
    u(x, \tau, F_t, Y_t, Y_{t-1}) = \mathbb{E}\left[ Z - Y_{t+1} \mid X_{\tau} = x,\, F_t, Y_t, Y_{t-1} \right].
\end{align}
This presents a roadblock: we must integrate $u$ to obtain $\hat{Y}_{t+1}$ from $Z$, but $u$ is an average over the very distribution $p(Y_{t+1}\mid F_t, Y_t, Y_{t-1})$ we are trying to sample from, and so cannot be computed directly. The conditional flow matching theorem \citep[Theorem 2]{lipman2022flow} provides a way forward. If we construct training pairs with predictors $(X_{\tau}, \tau, F_t, Y_t, Y_{t-1})$ and targets $(Z-Y_{t+1})$, and train a neural network $u_{\theta}$ to minimise the loss
\begin{align}
\label{eq:loss}
    \mathcal{L}_{\theta} = \mathbb{E}_{\tau \sim U[0, 1],\; (Y_{t+1}, Y_t, Y_{t-1}, F_t) \sim \mathcal{D},\; Z \sim \mathcal{N}(0, I)} \left[ \| u_{\theta} (X_{\tau}, \tau, F_t, Y_t, Y_{t-1}) - (Z-Y_{t+1})  \|^2 \right],
\end{align}
then the minimiser $u_{\theta}^*$ of this loss approximates the average in Equation \ref{eq:marginalvelocity}, which is exactly the velocity field $u$. In other words: constructing conditional velocities and training a network on these allows us to learn the entire probability flow field between $Z \sim \mathcal{N}(0, I)$ and $Y_{t+1} \sim p(Y_{t+1}\mid F_t, Y_t, Y_{t-1})$. Then, at inference time, we sample a forecast by drawing $Z \sim \mathcal{N}(0, I)$ and integrating $u_{\theta}^*$ from $\tau=1$ to $\tau=0$.

Under this setup, we are free to choose any architecture for $u_{\theta}$. We use the \texttt{UNet2DModel} from the HuggingFace Diffusers library \cite{vonplaten2022diffusers}, with four resolution levels (64, 128, 256 and 512 channels) joined by three stride-2 downsamplings, two ResNet blocks per level in the encoder (three in the decoder), and a single self-attention layer at the 50 km bottleneck, for a total of 56.6 M trainable parameters. This implements the DDPM U-Net \cite{ho2020denoising}, with each ResNet block using pre-activation GroupNorm \cite{wu2020group} and SiLU \cite{hendrycks2016gaussian, ramachandran2017searching, elfwing2018sigmoid}, and a sinusoidal embedding of the flow time $\tau$ added in every residual block. The sea ice concentration states $Y_t$ and $Y_{t-1}$ are concatenated to the forcing tensor $F_t$ (Section \ref{sec:formulation}) and the partially noised sea ice state $x$ (the interpolant $X_\tau$ during training) along the channel dimension at input-time. The network architecture is the same for both the Barents and Weddell regions.

\subsection{Training}
\label{sec:training}

Training follows Equation \ref{eq:loss} by sampling predictors $(X_{\tau}, \tau, F_t, Y_t, Y_{t-1})$ and targets $(Z-Y_{t+1})$ from the dataset, along with a flow time $\tau \sim U[0, 1]$. The U-Net then predicts $u_{\theta}$ as an estimate of $u$ and the parameters of the network are optimised against the mean-squared error between these two objects with standard mini-batch gradient descent. Recall that $Y_{t+1}, Y_t$ and $Y_{t-1}$ come from the Universit\"at Bremen ASI sea ice product and $F_t$ is a combination of meteorological data from ERA5, along with some static predictors (Sections \ref{sec:formulation}, \ref{sec:dataandpreprocessing}).

We train a model for the Barents region and the Weddell region separately, following the same protocol on each domain. Key training hyperparameters are summarised in Table \ref{tab:training}. Training was carried out using A100 GPUs on the UK's JASMIN supercomputer \cite{lawrence2013storing}. We use an AdamW optimiser ($\beta_1=0.9$, $\beta_2=0.95$, no weight decay) \cite{loshchilov2019adamw,kingma2015adam} with a linear-warmup, cosine-decay schedule over 200,000 optimisation steps: we linearly warm the learning rate from 3e-5 to a peak of 3e-4 over 2,000 steps, then cosine-decay to a minimum of 3e-5 over the remaining 198,000 steps. We clip gradients with a global norm of 1. We use an effective batch size of 16 on each region: we use 1 GPU at batch size 16 for the Barents domain, and 2 GPUs at batch size 8 synced via DDP for the Weddell domain. With 7,150 training samples in the training set (Section \ref{sec:dataandpreprocessing}), training at this effective batch size over 200,000 steps amounts to 447 epochs. Training the Barents model took just over 3 A100 days; training the Weddell model took just over 5 A100 days.

Training does not apply autoregressive rollouts: the model is only ever trained to predict the next-day's sea ice concentration field $Y_{t+1}$. At validation time, the learned probability flow $u_{\theta}$ is integrated from $\tau=1$ to $\tau=0$ on the flow-time grid of Section \ref{sec:inferenceandrollout}, with 20 first-order Euler steps (rather than more expensive Heun steps), to yield a sample $\hat{Y}_{t+1}$. This is compared against the observed $Y_{t+1}$ with standard mean-squared error loss to choose a validation checkpoint. While this method of checkpoint selection is rather primitive and does not select on the same objective as in training, 
we found the strategy to work effectively in practice and to produce checkpoints yielding high quality samples. 
Because a single sample's squared error includes its variance, however, this method favours low spread and in hindsight may be partially to blame for the observed underdispersion in Nilas forecasts (Section \ref{sec:discussion}).
For the Barents region, this best-checkpoint comes at 278 epochs; for the Weddell region, at 323 epochs.

It is common within the machine learning weather forecasting literature to pretrain on ERA5 and thereafter finetune on recent HRES-fc0 operational analysis to adapt to any distribution shift in the product used at inference-time \cite{lang2024aifs,bodnar2025aurora,subich2025eccc,alet2025fgn}. We experiment with this and achieve mixed results, as reported in Section \ref{sec:ablations}, but do not consider it a core part of our method. In any case, we implement finetuning over 2,535 samples from 2016-2022, where the meteorological fields of $F_t$ are sourced from HRES-fc0 instead of ERA5. Continuing from our best checkpoint in each region, we rewarm the learning rate from a minimum of 3e-6 to a peak of 3e-5 over 5,000 steps, then cosine-decay to a minimum of 3e-6 over 45,000 steps for a total of 50,000 finetuning steps; this amounts to 314 epochs. We keep the optimiser as AdamW and effective batch size as 16 as in base training. Again, we select the checkpoint with minimum validation mean-squared error: at epoch 32 for Barents finetuning, and epoch 31 for Weddell finetuning. Finetuning the Barents model took just under 1 A100 day; finetuning the Weddell model took just under 2 A100 days. 

For the ablation without weather forcing (Section \ref{sec:ablations}), we train a separate Barents model from scratch following the base training protocol, but with the meteorological channels removed; its ensemble spread comes only from the 16 initial noise samples.

\begin{table}
\caption{\textbf{Training configuration.} Base training uses ERA5 meteorological data. Finetuning continues from the selected base-trained checkpoint with HRES forecast-hour-0
(HRES-fc0) forcing. All runs use AdamW ($\beta_1=0.9$, $\beta_2=0.95$, no weight decay), an effective batch size of 16, gradient clipping at global norm 1.0, fp32 weights with TF32 matrix multiplication, and seed 2025. The learning rate warms up linearly from 0.1$\times$ to 1$\times$ its peak, then decays by cosine to 0.1$\times$ peak at the final step. The selected
checkpoint minimises validation MSE, computed from one 20-step Euler sample per day. Epochs are zero-indexed. Compute is wall-clock time $\times$ GPUs on NVIDIA A100 (40\,GB) GPUs, including
validation.}
\label{tab:training}
\begin{tabular*}{\textwidth}{@{\extracolsep{\fill}}lcccc@{}}
\toprule
& \multicolumn{2}{c}{Base training} & \multicolumn{2}{c}{Finetuning} \\
\cmidrule(lr){2-3}\cmidrule(l){4-5}
& Barents & Weddell & Barents & Weddell \\
\midrule
Forcing (statistics)      & \multicolumn{2}{c}{ERA5 (2002--2022)}     & \multicolumn{2}{c}{HRES-fc0 (2016--2022)} \\
Training period           & \multicolumn{2}{c}{Jun 2002 -- Dec 2022}  & \multicolumn{2}{c}{2016--2022} \\
Validation period         & \multicolumn{2}{c}{2023}                  & \multicolumn{2}{c}{19 Jan -- 31 Dec 2023} \\
Training samples (days)   & 7,150 & 7,147 & 2,535 & 2,535 \\
Validation samples (days) & 363 & 363 & 337 & 337 \\
GPUs $\times$ batch       & 1 $\times$ 16 & 2 $\times$ 8 & 1 $\times$ 16 & 2 $\times$ 8 \\
Peak learning rate        & \multicolumn{2}{c}{$3\times10^{-4}$}      & \multicolumn{2}{c}{$3\times10^{-5}$} \\
Warm-up steps             & \multicolumn{2}{c}{2,000 (1\%)}           & \multicolumn{2}{c}{5,000 (10\%)} \\
Total steps (epochs)      & \multicolumn{2}{c}{200,000 (447)}         & \multicolumn{2}{c}{50,000 (314)} \\
Selected epoch (step)     & 278 (124,713) & 323 (144,828) & 32 (5,247) & 31 (5,088) \\
Validation MSE, selected  & 0.0032 & 0.0037 & 0.0032 & 0.0038 \\
Validation MSE, final     & 0.0033 & 0.0038 & 0.0033 & 0.0039 \\
Compute (A100-days)       & 3.2 & 5.3 & 0.8 & 1.7 \\
\bottomrule
\end{tabular*}
\end{table}

\subsection{Inference and rollout}
\label{sec:inferenceandrollout}

To generate a one-day forecast $Y_{t+1}$, we sample $Z \sim \mathcal{N}(0, I)$ and integrate the trained network's predicted velocity field $u_{\theta}^*$ from $\tau_0=1$ to $\tau_N=0$. 
Following \citet{karras2022elucidating}, we fix a discrete grid of flow times $1 = \tau_0 > \tau_1 > \dots > \tau_N = 0$ defined by $\tau_i = \left( 1 - i/N \right)^{\rho}$ with $\rho=2$ and $N=20$, and integrate the ordinary differential equation defined by $u_{\theta}^*$ with their second-order Heun solver. Steps begin large near the noise distribution at $\tau_0=1$ and get smaller as we approach $\tau_N=0$. After integration, $\hat{Y}_{t+1}$ is clipped to [0, 1] and multiplied by an ocean-land mask to enforce forecast physicality.

Once we have obtained a one-day forecast $\hat{Y}_{t+1}$, we may iterate $t$ forwards: we set ``tomorrow's'' sea ice from this forecast to be ``today's'' sea ice with $\hat{Y}_{t+1} \rightarrow Y_t$, and ``today's'' sea ice to ``yesterday's'' with $Y_t \rightarrow Y_{t-1}$. We also update $F_t$ one day forward: since our weather forecast is available for valid times $t$ greater than initialisation time $t_0$ as soon as the weather forecast is run, we can construct $F_t$ for $t>t_0$. Autoregressively stepping with this process then allows us to forecast sea ice an arbitrary number of days into the future. In practice, we are limited only by the range of weather forecasts used to construct $F_t$.

To construct an ensemble forecast, we repeat this inference process: we randomly resample $Z \sim \mathcal{N}(0, I)$ and integrate $u_{\theta}^*$ with different ensemble weather forecast members in $\{F_t^{(m)}\}_{m=1}^M$. The process of constructing an autoregressive ensemble forecast is summarised in Figure \ref{fig:timeline}.

\subsection{Baselines}
\label{sec:baselines}

\begin{table}[t]
\centering
\caption{\textbf{Forecast products compared.} All products were regridded conservatively to the 6.25\,km evaluation grid and scored (bias-corrected) against AMSR2 (ASI) sea ice concentration and (as-issued) against MET Norway ice charts. Each forecast is keyed by its issue date $d$, which is also its first valid day, so lead $t$ verifies on day $d+t-1$. $n$ is the number of issue dates from 1 January 2024 to 31 December 2025 that each product shares with Nilas in the Barents Sea. IFS-ENS is scored on 27 issue dates: the 29th of each month (the 28th for February 2025), using 12\,UTC fields, and the case-study dates, using daily means. RTOFS begins on 27 January 2024 and changes model version during the test period. AICE begins on 21 March 2024 and neXtSIM-F ends in January 2025. Barents-2.5 combines all four cycles issued on $d$, so it carries up to 15\,h more information than Nilas, and has 24 members on 660 of its 728 dates. Bias correction needs each product's previous run (Methods), so against ASI the corrected AICE and Barents-2.5 are scored on 622 and 725 of these dates. In the Weddell Sea, persistence and climatology ($n = 730$), IFS-ENS ($n = 27$) and RTOFS ($n = 704$) are available.}
\label{tab:baselines}
\setlength{\tabcolsep}{4pt}
\renewcommand{\arraystretch}{1.15}
\begin{tabularx}{\textwidth}{@{}
    >{\raggedright\arraybackslash}p{6.2em}
    >{\raggedright\arraybackslash}X
    >{\centering\arraybackslash}p{4.2em}
    >{\centering\arraybackslash}p{3.8em}
    >{\raggedright\arraybackslash}X
    >{\raggedright\arraybackslash}X
    >{\raggedleft\arraybackslash}p{3.0em}
    >{\raggedleft\arraybackslash}p{1.9em}@{}}
\toprule
Product & Type & Members & Grid & Atmospheric forcing & Sea ice initial state & Lead (days) & $n$ \\
\midrule
Nilas & Generative ML (flow matching) & 16 & 6.25\,km & AIFS-ENS, 00\,UTC $d$ & AMSR2 (ASI) to $d-1$ & 15 & 730 \\
\addlinespace
Persistence & Reference & 1 & 6.25\,km & --- & AMSR2 (ASI), $d-1$ & 15 & 730 \\
Climatology & Reference & 1 & 6.25\,km & --- & AMSR-E/AMSR2 (ASI), 2002--2022 mean & 15 & 730 \\
IFS-ENS \cite{ecmwf2023ifsens,ecmwf2024ifsens,zuo2019ocean5} & Coupled atmosphere--ocean--sea-ice ensemble (NEMO--LIM2) & 50 & 0.25\textdegree & Coupled (own atmosphere), 00\,UTC $d$ & OCEAN5 ocean--sea-ice analysis (NEMOVAR) & 15 & 27 \\
AICE \cite{palerme2025aice} & Deterministic ML (U-Net) & 1 & 5\,km & ECMWF HRES & AMSR2 (reSICCI3LF), $d-1$ & 10 & 634 \\
neXtSIM-F \cite{williams2021nextsimf} & Sea ice model (Lagrangian) & 1 & $\sim$10\,km & ECMWF HRES; TOPAZ ocean & US NIC ice charts, nudged daily & 9 & 389 \\
RTOFS \cite{noaa2026rtofs,metzger2014usnavy} & Coupled ocean--sea-ice model (HYCOM--CICE4) & 1 & 1/12\textdegree & NCEP GFS (GDAS for the nowcast) & AMSR2 + SSMIS via data assimilation, to $d-1$ & 8 & 704 \\
Barents-2.5 \cite{rohrs2023barents} & Coupled \mbox{ocean--sea-ice} ensemble & 24 (6--24) & 2.5\,km & ECMWF Ens (20), AROME-Arctic (4) & AMSR2 (reSICCI3LF) via EnKF, 00\,UTC $d$ & 4 & 728 \\
\bottomrule
\end{tabularx}
\end{table}

We compare Nilas forecasts against seven baselines: persistence, climatology, IFS-ENS, RTOFS, AICE, neXtSIM-F, and Barents-2.5. These baseline forecast methods are summarised in Table \ref{tab:baselines} and described in more detail below. Throughout, we indicate the issue date of a forecast by $d$ and the daily lead time step within a forecast with $t$. Note that for the deterministic baselines (persistence, climatology, AICE, RTOFS, neXtSIM-F) the fair CRPS reported reduces to MAE, and fair SPS reduces to IIEE.

\bmhead{Persistence}

A simple but effective baseline at short lead times, persistence assumes no change in sea ice conditions over the forecast period: $\hat{Y}_{d,t}^{\mathrm{persistence}} = Y_{d-1}$ for all $t > 0$. %

\bmhead{Climatology}

Expressing the mean sea ice conditions for a particular day of year, climatology is mathematically defined as $\hat{Y}_{d,t}^{\mathrm{climatology}} = C_{d+t-1}$ where $C_j = \frac{1}{\left|\mathcal{Y}\right|} \sum_{y \in \mathcal{Y}} Y_{\mathrm{year}=y,\; \mathrm{doy}=j}$ for years $\mathcal{Y} = \{ 2002, \dots, 2022 \}$. Climatology is computed over the dates of the training set, 2002-2022, and therefore will tend to overestimate sea ice concentration in a warming world (especially in the Arctic \cite{stroeve2018changing,onarheim2018seasonal}; and increasingly so over recent years in the Antarctic \cite{purich2023record}). %

\bmhead{IFS-ENS}

IFS-ENS is the ensemble configuration of the Integrated Forecasting System (IFS), the European Centre for Medium-Range Weather Forecasts' coupled atmosphere--ocean--sea ice global forecasting model \cite{ecmwf2023ifsens,ecmwf2024ifsens}. Each day at 00 UTC, 50 perturbed members (plus an unperturbed control, which we omit) run to 15 days, with the atmosphere coupled from the first time step to the NEMO 3.4 ocean model \cite{madec2012nemo} and LIM2 sea ice model \cite{fichefet1997sensitivity} on a 0.25\textdegree{} grid. Ocean and sea ice initial conditions come from ECMWF's OCEAN5 analysis \cite{zuo2019ocean5}, which assimilates satellite sea ice concentration with NEMOVAR. Two IFS cycles span our test period: Cy48r1, and Cy49r1 from 12 November 2024. We consider the sea ice area fraction (\texttt{ci}) of all 50 perturbed members, masked with the IFS land--sea mask before regridding. Because these forecasts must be (slowly) retrieved from ECMWF's tape archive, we score only 27 issue dates: the 29th of each month in 2024 and 2025 (the 28th for February 2025), using 12 UTC fields, and the SD056 case-study dates, using daily means.

\bmhead{AICE}

AICE is MET Norway's operational data-driven sea ice forecast model for the European Arctic \cite{palerme2025aice,palerme2024improving}. AICE uses a 39 million parameter U-Net backbone with five downsampling and upsampling stages, residual connections, and attention trained on a mean squared error loss to predict sea ice concentration at 1 to 10 day lead times. Unlike Nilas, AICE uses a separate network unique to each lead time, one for each target day 1 to 10. Similar to Nilas, AICE ingests the previous two days of AMSR2 derived sea ice concentration (although from a different product, namely reSICCI3LF \cite{rusin2024resolution} rather than ASI), 2m temperature and 10m wind forecasts from ECMWF HRES, and a land-sea mask as predictors. Unlike Nilas, AICE averages the forecast weather conditions going into each network from the issue time to the target time. AICE predicts AMSR2 reSICCI3LF sea ice concentration on a 5 km domain slightly larger than the Barents domain which includes the Fram Strait, and runs operationally on a daily basis since March 2024.

\bmhead{neXtSIM-F}

neXtSIM-F is the Copernicus Marine Service Arctic Sea Ice Forecast \cite{williams2021nextsimf,cmems2026nextsimf}, run operationally as \texttt{ARCTIC\_ANALYSISFORECAST\_PHY\_ICE\_002\_011} in CMEMS since July 2020. This system uses the neXtSIM Lagrangian finite-element sea ice model with brittle Bingham-Maxwell rheology as a backbone, and forces the model with ECMWF IFS atmospheric forecasts and TOPAZ ocean forecasts. Forecasts during our evaluation period are initialised from the previous run, with concentration nudged towards the US National Ice Centre's daily marginal ice zone charts \cite{usnic2020miz} and thickness (October to April only) nudged towards CS2SMOS \cite{ricker2017cs2smos}. Each run consists of a one-day hindcast and nine-day forecast.

\bmhead{RTOFS}

RTOFS is NOAA's Global Real-Time Ocean Forecast System \cite{noaa2026rtofs}, run operationally by the National Centers for Environmental Prediction. It couples the HYCOM ocean model \cite{bleck2002oceanic} on a 1/12\textdegree{} tripolar grid to the CICE version 4 sea ice model \cite{hunke2010cice4}, following the US Navy's Global Ocean and Arctic Ice Prediction Systems \cite{metzger2014usnavy}. Each daily 00 UTC run begins with a 24-hour nowcast, forced by NCEP's atmospheric analysis and assimilating satellite and in-situ observations including AMSR2 and SSMIS sea ice concentration, followed by a deterministic forecast forced by 3-hourly NCEP GFS fluxes to 8 days. We take daily means of the hourly-to-3-hourly forecast fields. The public archive begins on 27 January 2024, and we note that the system was upgraded twice within our test period (v2.3 to v2.4 in September 2024, and to v2.5 in July 2025).

\bmhead{Barents-2.5}

Barents-2.5 is MET Norway's operational coupled ocean (ROMS 3.7, \cite{shchepetkin2005regional}) and sea ice (CICE 5.1, \cite{hunke2017cice}) ensemble for the Barents Sea region \cite{rohrs2023barents}, run at a 2.5 km resolution. Twenty-four ensemble members run daily, in four waves of six, initialised at 00, 06, 12, and 18 UTC. Atmospheric forcing for 20 members (5 at each initialisation time) comes from ECMWF-IFS ensemble members, with the remaining 4 members (1 at each initialisation time) being forced by AROME-Arctic \cite{muller2017arome}. An ensemble Kalman filter assimilates AMSR2 reSICCI3LF \cite{rusin2024resolution} sea ice concentration, satellite-derived sea surface temperature, and in-situ hydrography (salinity and temperature observations from ships, buoys, and floats). Forecasts run at an hourly step out to 66 hours; we take daily means of each ensemble member in our evaluations.

\subsection{Evaluation}
\label{sec:evaluation}

To ensure a fair comparison, we first conservatively regrid all products to a common 6.25 km grid using \texttt{xesmf} \cite{zhuang2018xesmf} before applying the following scoring metrics. In head-to-head comparisons between Nilas and a baseline, we consider only dates in 2024 and 2025 for which both products are available, and note the number of common dates by $n$. We bias correct all baseline forecast products when scoring against ASI (note exceptions below) to avoid penalising the day-0 offset which may exist between the ASI product and their initial sea ice state. In the notation of Section~\ref{sec:formulation}, a forecast issued on day $d$ has $Y_0=Y_{d-1}$ and $Y_{-1}=Y_{d-2}$ (the last two AMSR2 days), is forced by the AIFS-ENS run of 00 UTC on $d$ (with HRES-fc0 for forcing times before it), and its step $t$ is lead $t$, verifying on $v=d+t-1$. All scores are computed over a fixed set $\Omega$ of ocean cells: the AMSR2 ASI ocean mask in the Weddell Sea ($| \Omega | = 169,982$), and the intersection of the AMSR2 ASI ocean mask with the AICE domain in the Barents Sea ($| \Omega | = 88,565$), so that every product is scored on the same cells.

\bmhead{Bias correction}

Broadly, our method follows \citet{palerme2025aice}. For every lead and ensemble member of each baseline forecast, we remove the two-dimensional offset field between the model's representation of $d-1$ (the day before issue date) and the AMSR2 ASI retrieval for $d-1$, then clip the resulting field to [0, 1]. The model's representation of $d-1$ depends on the model: for neXtSIM-F and RTOFS, the model's representation of $d-1$ is simply the hindcast/nowcast day; for Barents-2.5, IFS-ENS, and AICE, this is the first day ensemble mean from the previous day's forecast run. Mathematically, this gives us the bias corrected forecasts as:
\begin{align}
\hat Y^{\mathrm{bc},(m)}_{d,t} &= \mathrm{clip}_{[0,1]}\Big[\hat Y^{(m)}_{d,t} - \big(\tilde Y_{d-1} - Y_{d-1}\big)\Big], \\
\tilde Y_{d-1} &=
\begin{cases}
\dfrac{1}{M_{d-1}}\displaystyle\sum_{m=1}^{M_{d-1}} \hat Y^{(m)}_{d-1,1} & \text{Barents-2.5, IFS-ENS, AICE},\\[1.5ex]
\hat Y_{d,0} & \text{RTOFS, neXtSIM-F},
\end{cases}
\end{align}
 where $d$ is the issue date, $t$ is the lead time, and $\tilde{Y}_{d-1}$ is the model's representation of $d-1$ (hindcast or previous day's day-one forecast). Because members are clipped after the shift, the correction can reduce ensemble spread where members saturate at 0 and 1. The offset reflects differences between ASI, the product Nilas trains on and scores on, and the retrievals each product assimilates or is trained on (reSICCI3LF for AICE and Barents-2.5), not only data-assimilation artefacts. 
 
 Note that ice edge length (Figure~\ref{fig:scorecard}d) and the ice chart verification (Figure~\ref{fig:scorecard}f) use the forecasts as issued, without correction. AICE has no previous run on its first issue date (21 March 2024) or on 11 later dates without a run on $d-1$, which leaves $n=622$ corrected dates for AICE ($n=634$ raw).

\bmhead{Continuous ranked probability score}

The continuous ranked probability score (CRPS) is the integral of the squared difference between a probabilistic forecast's cumulative distribution function and a step function at the verifying observation. Intuitively, CRPS considers both the mean and spread of a forecast, penalising forecasts that are confidently wrong or underconfidently correct. It is a strictly proper score \cite{gneiting2007strictly}, and for a deterministic forecast, it reduces to the mean absolute error \cite{hersbach2000decomposition}. For a finite ensemble $x_{1:M}$ with $M$ members and a verifying observation $y$, the fair estimator of CRPS \cite{ferro2014fair} at a pixel-wise level is written:

\begin{align}\label{eq:crps}
\mathrm{CRPS}_\text{fair}(x_{1:M},y) = \frac1M\sum_{m=1}^{M}\lvert x_m-y\rvert \;-\; \frac{1}{2M(M-1)}\sum_{m=1}^{M}\sum_{m'=1}^{M}\lvert x_m-x_{m'}\rvert.
\end{align}

To evaluate a forecast over a domain $\Omega$, we take the pixelwise mean CRPS for each issue date $d$ and leadtime $t$ with valid time $v=d+t-1$ to obtain $\mathrm{CRPS}_{d,t} = \frac{1}{|\Omega|}\sum_{i\in\Omega}\mathrm{CRPS}_\text{fair}(\hat Y^{(1:M)}_{d,t,i},\,Y_{v,i})$.

\bmhead{Root mean squared error}

The pixelwise root mean squared error (RMSE) between the ensemble mean (deterministic) forecast $\bar{Y}_{d, t}$ and verifying observation $Y_v$ is defined as $\mathrm{RMSE}_t = \sqrt{\frac{1}{|D_t|}\sum_{d\in D_t}\frac{1}{|\Omega|}\sum_{i\in\Omega}(\bar Y_{d,t,i}-Y_{v,i})^2}$, the root of the date-averaged mean squared error, as in WeatherBench 2 \cite{rasp2024weatherbench2}.

\bmhead{Anomaly correlation coefficient}

The anomaly correlation coefficient (ACC) measures a forecast's ability to capture the pattern of departure from climatology, independent of amplitude. Denoting the forecast anomaly as $A=\bar{Y}_{d,t}-C_{\mathrm{doy}(v)}$ and observation anomaly as $B=Y_v-C_{\mathrm{doy}(v)}$, over domain $\Omega$ we have $\mathrm{ACC}_{d,t} = ( \sum_{i\in\Omega} A_i B_i ) / \sqrt{\sum_{i\in\Omega} A_i^2\,\sum_{i\in\Omega} B_i^2}$. Note that this is the uncentred form of ACC, following the convention of WeatherBench 2 \cite{rasp2024weatherbench2}.

\bmhead{Integrated ice edge error and spatial probability score}

The integrated ice edge error (IIEE) \cite{goessling2016iiee} quantifies the area of mismatch between the ensemble mean forecast and observed ice edge, typically defined as the 15\% sea ice concentration contour. Let the area of overprediction (where ice is forecast but not observed) be denoted $A^+_{d,t} = a \sum_{i \in \Omega} \mathbb{I}[\bar{Y}_{d,t,i} \geq 15\% \text{ and } Y_{v,i} <15\%]$ and the area of underprediction (where ice is observed but not forecast) be denoted $A^-_{d, t} = a \sum_{i \in \Omega} \mathbb{I}[\bar{Y}_{d,t,i} < 15\% \text{ and } Y_{v,i} \geq 15\%]$, where $\mathbb{I}[\cdot]$ is the indicator function and $a$ is the cell area, in km$^2$. Then $\mathrm{IIEE}_{d,t}=A^+_{d,t} + A^-_{d,t}$ and the bias score $\alpha^{\mathrm{IIEE}}_{d, t}=A^+_{d,t} - A^-_{d,t}$.

The spatial probability score (SPS) introduced in \citet{goessling2018sps} generalises the IIEE to an ensemble forecast setting; the deterministic case of the SPS reduces to the IIEE. For an ensemble forecast step $\hat{Y}_{d,t}$, define $P_{d, t, i}=\frac{1}{M} \sum_{m=1}^M \mathbb{I}[ \hat{Y}_{d, t, i}^{(m)} \geq 15\%]$ as the proportion of ensemble members predicting ice in cell $i$. Define $O_{v,i}$ similarly for observations as $O_{v,i} = \mathbb{I}[ Y_{v, i} \geq 15\%]$. Then the SPS is simply the area-integrated Brier score for the ice event: $\mathrm{SPS}_{d, t}=a\sum_{i\in \Omega}(P_{d,t,i} - O_{v,i})^2$. This is biased for finite ensembles; the fair correction following \citet{ferro2014fair} is given by $\mathrm{SPS}^{\mathrm{fair}}_{d,t} = \mathrm{SPS}_{d,t} - \frac{a}{M-1}\sum_{i \in \Omega} P_{d, t, i}(1 - P_{d, t, i})$.

\bmhead{Ice edge length}

To define the ice edge length, we must first define the ice edge. Following \citet{melsom2019validation}, we say that the ice edge $\mathcal{E}$ of a sea ice concentration field $Y$ is given by the set of ocean (non-land) cells with at least 15\% concentration and at least one four-neighbour (above, below, left, right) ocean cell with less than 15\% concentration: $\mathcal E(Y) = \{ i\in\Omega: Y_i\ge 15\% \text{ and } \exists\, j\in\mathcal N_4(i)\cap\Omega \text{ with } Y_j< 15\% \}$. Then the ice edge length $L$ is the cell edge length times the number of cells in this set: $L(X) = \ell \lvert \mathcal{E}(X)\rvert$. For an ensemble forecast, we define the mean edge length as the average per-member edge length, i.e. $\bar L_{d,t} = \frac{1}{M}\sum_{m=1}^M L(\hat Y^{m}_{d,t})$ since the ensemble mean field's ice edge is blurred and therefore short by construction. Given that ice edge length is simply a diagnostic and not a score, we compare $\bar L_{d,t}$ to the observed edge length $L(Y_v)$ and make conclusions from this comparison.

\bmhead{Spread-skill ratio}

We compute the spread-skill ratio \cite{fortin2014spread} of an ensemble forecast with
\begin{align}
\mathrm{SSR}_t=\sqrt{\frac{\sum_{d}\frac{M_d+1}{M_d}\,\frac{1}{|\Omega|}\sum_{i\in\Omega}s^2_{d,t,i}}{\sum_{d}\mathrm{RMSE}^2_{d,t}}}\quad \text{where} \quad
s^2_{d,t,i}=\frac{1}{M_d-1}\sum_{m=1}^{M_d}\big(\hat Y^{(m)}_{d,t,i}-\bar Y_{d,t,i}\big)^2.
\end{align}

Note that the sums run over the issue dates scored at lead $t$. Variances and squared errors are pooled over cells and dates before the ratio is formed following \citet{rasp2024weatherbench2}, so the denominator is $\mathrm{RMSE}_t$, which is itself pooled over dates.

\bmhead{Rank histogram}

We construct rank histograms \cite{anderson1996method, talagrand1997evaluation} by ranking each observation among the $M$ ensemble members. For issue date $d$, lead $t$ and cell $i$, let $b_i = \#\{m : \hat Y^{(m)}_{d,t,i} < Y_{v,i}\}$ be the number of members below the observation and $e_i = \#\{m : \hat Y^{(m)}_{d,t,i} = Y_{v,i}\}$ the number equal to it. Because concentration saturates at 0 and 1, ties are common: about 9\% of the cells we rank have $e_i > 0$. Following \citet{hamill2001rank}, we assign each observation a rank uniformly at random among those compatible with its ties, $r_i = b_i + U_i$ with $U_i \sim \mathcal{U}\{0, \dots, e_i\}$. To prevent the histogram from being dominated by ice-free cells with no spread among members, we rank only cells with observed or predicted ice, $\Omega_{\mathrm{ice}} = \{ i \in \Omega : Y_{v,i} \geq 15\% \text{ or } \bar{Y}_{d,t,i} \geq 15\% \}$, and pool the ranks over all such cells and issue dates at each lead. A flat histogram indicates calibration, a U-shape underdispersion, an inverted U-shape overdispersion, and a slope a bias \cite{hamill2001rank}.

\bmhead{Power spectra}

We compute power spectra (Extended Data \ref{fig:spectra}) over a land-free square window of $N \times N = 64 \times 64$ grid cells (400 $\times$ 400\,km) in the Barents region, between Svalbard, Franz Josef Land and Novaya Zemlya; excluding land prevents the step change at the coastline from dominating the spectrum. For a sea ice concentration field $Y_{jl}$, with $j$ indexing rows and $l$ columns ($j, l = 0, \dots, N-1$), we compute the unnormalised 2D discrete
Fourier transform
\begin{align}\label{eq:fourier}
    \mathcal{F}(k_x,k_y) = \sum_{j=0}^{N-1}\sum_{l=0}^{N-1} w_{jl}\,\big(Y_{jl}-\langle Y\rangle\big)\,e^{-2\pi i\,(k_x l + k_y j)/N},\qquad k_x,k_y\in\{-\tfrac N2,\dots,\tfrac N2-1\},
\end{align}
where $k_x$ and $k_y$ are wavenumbers along the grid's $x$ and $y$ axes, in cycles per window. Here $\langle Y\rangle = N^{-2}\sum_{j,l} Y_{jl}$ is the window mean, and $w_{jl} = h_j h_l$ is a separable Hann taper with $h_j = \sin^2\!\big(\pi (j+1)/(N+1)\big)$, rescaled such that $N^{-2}\sum_{j,l} w_{jl}^2 = 1$, suppressing leakage from the non-periodic window edges. We then bin by radial wavenumber $\kappa = \sqrt{k_x^2 + k_y^2}$, corresponding to wavelength
$\lambda = 400\,\mathrm{km}/\kappa$, into unit-width annuli
$\mathcal B_b = \{(k_x,k_y): b-\tfrac12 \le \kappa < b+\tfrac12\}$, and take the mean power in each annulus multiplied by its area $2\pi b$:
\begin{align}\label{eq:power}
    E(b) = \frac{2\pi b}{\lvert\mathcal B_b\rvert}\sum_{(k_x,k_y)\in\mathcal B_b}\big\lvert \mathcal{F}(k_x,k_y)\big\rvert^2, \qquad b = 1,\dots,31,
\end{align}
spanning wavelengths from 400 to 12.9\,km. 
Spectra are computed for the observed field, each Nilas member, the Nilas ensemble mean, AICE and persistence, and averaged over issue dates (and, for Nilas, over members) at each lead. %

\subsection{PolarRoute}
\label{sec:polarroute}

\begin{table}
\centering
\caption{\textbf{Passage-planning configuration for the SD056 case study.} PolarRoute and
MeshiPhi settings not listed are package defaults. Single-field passages (persistence and the
verifying optimum) and the ensemble-optimal passage share every setting except the mesh
and vessel rows marked as ensemble-specific. Thickness and density come from MeshiPhi's
regional summer look-up tables and are identical in every member.}
\label{tab:routing}
\setlength{\tabcolsep}{4pt}
\renewcommand{\arraystretch}{1.15}
\begin{tabularx}{\textwidth}{@{}>{\raggedright\arraybackslash}p{11em}>{\raggedright\arraybackslash}X@{}}
\toprule
Setting & Value \\
\midrule
Software & PolarRoute 1.1.11, MeshiPhi 2.3.1, with the extensions described in Methods \\
Region & 60--65\textdegree\,S, 51--62\textdegree\,W \\
Start and end & Bransfield Strait
  (61.60\textdegree\,S, 53.99\textdegree\,W) to Antarctic Sound (63.57\textdegree\,S, 56.43\textdegree\,W) \\
Concentration input & 6.25\,km fields: AMSR2 (ASI), or each of the 16 Nilas members \\
Bathymetry & ETOPO 2022, 15\,arcsec; minimum depth 10\,m \\
Thickness; density & 1.20\,m; 875\,kg\,m$^{-3}$ (Western Weddell, summer) \\
Currents and wind & None \\
Concentration splitting & Thresholds 5, 35 and 80\,\%; at least 5 data points per cell \\
Mesh, single field & 1\textdegree{} root cells, split depth 6 (finest 0.016\textdegree) \\
Mesh, ensemble & 0.25\textdegree{} root cells, split depth 4 (finest 0.016\textdegree);
  a cell splits where any member is heterogeneous; cells outside the forecast domain closed \\
Vessel & RRS \emph{Sir David Attenborough} (SDA): maximum speed 26\,km\,h$^{-1}$, beam 24\,m,
  force limit 96.6\,kN, sea ice concentration limit 100\,\% \\
Vessel, ensemble & Per-cell speed: harmonic mean over members; fuel rate: time-weighted mean \\
Objective & Passage time (fuel reported but not optimised as objective) \\
Costing & All passages re-costed on the AMSR2 field of 28 December 2025 \\
Heavy ice & Distance through concentration $\geq 50$\,\% on that field \\
\bottomrule
\end{tabularx}
\end{table}

In our case study routing the RRS \textit{Sir David Attenborough} (Section \ref{sec:sd056}), we compute and score  passages using PolarRoute 1.1.11\footnote{\url{https://github.com/bas-logist/PolarRoute}} on meshes generated by MeshiPhi 2.3.1.\footnote{\url{https://github.com/bas-amop/MeshiPhi/}} These systems are fully described in \citet{smith2022arxiv, smith2025jair} but we briefly summarise their function here. MeshiPhi first discretises the domain of interest (Figure \ref{fig:sd056}) into a quadtree by recursively splitting cells where sea ice concentration crosses 5\%, 35\%, and 80\% thresholds. PolarRoute then maps this mesh of concentrations into a field of ice resistance based on a vessel model and regional ice thickness and density normals. The vessel model then maps this ice resistance to per-cell speed and fuel consumption rates. Given start and end points in the cell graph, a Dijkstra search over edges weighted by travel time finds the fastest passage, and this passage is iteratively smoothed into a final route. We use these packages in the configuration detailed in Table \ref{tab:routing}; values not specified resolve to library defaults.

To assess the impact of forecast accuracy on passage cost, we first establish a baseline by solving for optimal routes on persistence forecasts issued 26, 27 and 28 December (the AMSR2 fields of 25, 26 and 27 December). We also solve for the optimal ``oracle'' route given the observed AMSR2 ASI sea ice concentration for 28 December 2025. We then compare these routes by costing them against the observed field for 28 December: the ``oracle'' route planned on this field provides a lower bound for travel time and fuel consumption, while routes solved on the persisted fields and sailed on the observed field will incur higher costs. 

This process must be modified to assess Nilas and IFS-ENS ensemble forecasts. Speed and fuel use are non-linear in response to sea ice concentration; solving for a route on the (unphysical) ensemble mean forecast will systematically underestimate the expected travel time and fuel use. In light of this, we develop a simple method to solve for an ``ensemble-aware'' route within PolarRoute, planning against all $M$ ensemble members at once ($M=16$ for Nilas, 50 for IFS-ENS) to minimise expected passage time. Let $\ell_i$ be the distance a passage $\gamma$ runs in cell $i$, $V_i^{(m)}$ the vessel speed in cell $i$ under forecast member $m$, and $\phi_i^{(m)}$ the rate of fuel consumption under forecast member $m$. Then the expected travel time $\mathcal{T}$ is given by

\begin{align}
    \mathbb E_m\big[\mathcal T(\gamma)\big] = \sum_{i\in\gamma}\frac{\ell_i}{\bar V_i},\qquad
    \bar V_i = \Big(\frac1M\sum_{m=1}^M\frac{1}{V_i^{(m)}}\Big)^{-1},
\end{align}

where $\bar V_i$ is the harmonic mean of per-cell speeds, and

\begin{align}
\mathbb E_m\big[\mathcal F(\gamma)\big] = \sum_{i\in\gamma}\bar\phi_i\,\frac{\ell_i}{\bar V_i},\qquad
\bar\phi_i = \frac{\sum_m \phi_i^{(m)}/V_i^{(m)}}{\sum_m 1/V_i^{(m)}},    
\end{align}

where $\bar\phi_i$ is the time-weighted mean of the per-cell fuel rate. Thus, with $\bar V_i$ and $\bar \phi_i$, PolarRoute is able to solve for the ensemble-optimal route $\gamma$; the Dijkstra solver needs no modification. The graph over which $\gamma$ is solved is constructed by meshing each ensemble member's forecast field individually, then considering the common refinement of these meshes. 

We solve for the ensemble-optimal routes on Nilas forecasts 
issued on 26, 27 and 28 December (using AMSR2 up to 25, 26 and 27 December; leads 3, 2 and 1) with valid time 28 December, and cost these routes on the observed AMSR2 ASI sea ice concentration field for 28 December, in the same solve-on-forecast, evaluate-on-truth manner as with the persistence baseline. We then report the gap in travel time and fuel use
between Nilas-based forecasts and persistence-based forecasts as our headline result.

\backmatter

\bmhead{Acknowledgments}

We thank Martin Rogers for sharing his expertise regarding various sea ice remote sensing products and their shortcomings. We further thank Jonas Scholz, Anna Allen, Will Tebbutt, and John Bronskill for constructive discussions throughout the development of this paper. We also thank the crew of the RRS \textit{Sir David Attenborough} for their helpful feedback before, during, and after cruise SD056. Model development, training, and evaluation was carried out on both the British Antarctic Survey HPC and JASMIN HPC; we thank the teams supporting both of these computing centres.

\bmhead{Funding}

Andrew McDonald's PhD is funded by the Gates Cambridge Scholarship and supported in-kind by the UKRI Centre for Doctoral Training (CDT) in the Application of Artificial Intelligence to the Study of Environmental Risks (AI4ER). Andrew's time on the RRS \textit{Sir David Attenborough} during Cruise SD056 was supported by the British Antarctic Survey's Collaborative Antarctic Science Scheme. Jonathan Smith is supported by Logist -- AI for environmentally aware decision support -- funded under the National Environmental Research Council (NERC) Transformation programme. J. Scott Hosking is funded by the Alan Turing Institute. Richard E. Turner is supported by the EPSRC Probabilistic AI Hub (EP/Y028783/1).

\bmhead{Competing interests}

The authors declare no competing interests.

\bmhead{Data availability}

All data used to train and evaluate Nilas are publicly available. The one exception is the neXtSIM-F forecast archive, described below. ASI sea ice concentration from AMSR-E and AMSR2 \cite{spreen2008amsr} is distributed by the University of Bremen.\footnote{\url{https://data.seaice.uni-bremen.de/}}
ERA5 reanalysis \cite{hersbach2020reanalysis} was accessed through the analysis-ready, cloud-optimised ARCO-ERA5 store \cite{carver2023arco}.\footnote{\url{https://console.cloud.google.com/storage/browser/gcp-public-data-arco-era5}}
HRES-fc0 operational analyses were obtained from WeatherBench2 \cite{rasp2024weatherbench2} for 2016--2022 and from ECMWF Open Data, via Herbie \cite{blaylock2026herbie}, thereafter. IFS-ENS weather forecasts \cite{ecmwf2023ifsens,ecmwf2024ifsens} were obtained from ECMWF Open Data\footnote{\url{https://www.ecmwf.int/en/forecasts/datasets/open-data}} via Herbie, and from Dynamical.org's Zarr archive \cite{dynamical2026ifsens}.\footnote{\url{https://dynamical.org/catalog/ecmwf-ifs-ens-forecast-15-day-0-25-degree/}}
AIFS-ENS forecasts \cite{lang2026aifs} from 2 July 2025 onwards were obtained from ECMWF Open Data via Herbie. Earlier AIFS-ENS forecasts were generated by running the publicly released AIFS-ENS v1.0 checkpoint\footnote{\url{https://huggingface.co/ecmwf/aifs-ens-1.0}} from IFS-ENS initial conditions retrieved from the ECMWF MARS archive.

AICE \cite{palerme2025aice} and Barents-2.5 \cite{rohrs2023barents} forecasts are archived on the MET Norway THREDDS server.\footnote{\url{https://thredds.met.no/}}
Global RTOFS forecasts \cite{noaa2026rtofs,garraffo2020rtofsda} are available through the NOAA Open Data Dissemination programme.\footnote{\url{https://registry.opendata.aws/noaa-rtofs/}}
IFS-ENS sea ice cover forecasts were retrieved from the ECMWF MARS archive and are available subject to ECMWF's terms of use. neXtSIM-F forecasts \cite{williams2021nextsimf} are distributed in near-real-time by the Copernicus Marine Service as product \texttt{ARCTIC\_ANALYSISFORECAST\_PHY\_ICE\_002\_011}.\footnote{\url{https://data.marine.copernicus.eu/product/ARCTIC_ANALYSISFORECAST_PHY_ICE_002_011/description}} The archive of past forecast runs used here was obtained from NERSC by personal communication and is available from them on reasonable request. MET Norway ice charts, used for independent verification in Figure~\ref{fig:scorecard}f, are distributed by the Copernicus Marine Service as product \texttt{SEAICE\_ARC\_SEAICE\_L4\_NRT\_OBSERVATIONS\_011\_002}\cite{cmems2026icecharts}.\footnote{\url{https://data.marine.copernicus.eu/product/SEAICE_ARC_SEAICE_L4_NRT_OBSERVATIONS_011_002/description}} 
Nilas forecasts for the 2024--2025 test period in both domains, together with the trained model weights, will be made available on Zenodo following acceptance to a journal.

\bmhead{Code availability}
Code for training, running and evaluating Nilas, and for reproducing the figures, will be made available on GitHub and Zenodo following journal acceptance. Nilas is built on PyTorch \cite{paszke2019pytorch} and the HuggingFace Diffusers library \cite{vonplaten2022diffusers}. Regridding uses xESMF \cite{zhuang2018xesmf}. Passage planning uses PolarRoute 1.1.11 (\url{https://github.com/bas-amop/PolarRoute}) and MeshiPhi 2.3.1 (\url{https://github.com/bas-amop/MeshiPhi}). All figures were generated with Matplotlib \cite{hunter2007matplotlib} and Cartopy \cite{metoffice2010cartopy}. Coastlines in Figs.~\ref{fig:overview} and \ref{fig:sd056} and Extended Data Fig.~\ref{fig:domains} are from Natural Earth at 1:10m scale,\footnote{\url{https://www.naturalearthdata.com/}} drawn with Cartopy. Land in all other spatial plots is defined by the ASI land mask.

\bmhead{Author contribution}

A.M., J.S., R.E.T.\ and J.S.H.\ conceived the study, and R.E.T.\ and J.S.\ shaped the framing of the paper. A.M.\ developed the methodology and software, curated the data, trained and evaluated the models, carried out the Storm Ingunn and SD056 case studies, produced the figures and wrote the original draft. J.S.\ and R.E.T.\ contributed to the methodology for probabilistic modelling, forecast evaluation and passage planning, and guided the design of the Storm Ingunn case study. J.S.\ guided the use of PolarRoute and MeshiPhi. A.F.\ guided the design of the SD056 case study, contributed ideas to the system's development during the cruise, and assessed the physical plausibility of the forecasts throughout. R.E.T., J.S.\ and J.S.H.\ supervised the work and secured funding, and R.E.T.\ and J.S.\ provided resources. All authors reviewed and edited the manuscript.

\begin{appendices}
\setcounter{figure}{0}
\renewcommand{\thefigure}{A\arabic{figure}}
\renewcommand{\theHfigure}{A\arabic{figure}}

\section*{Extended Data}

\begin{figure}[h]
    \centering
    \includegraphics[width=\linewidth]{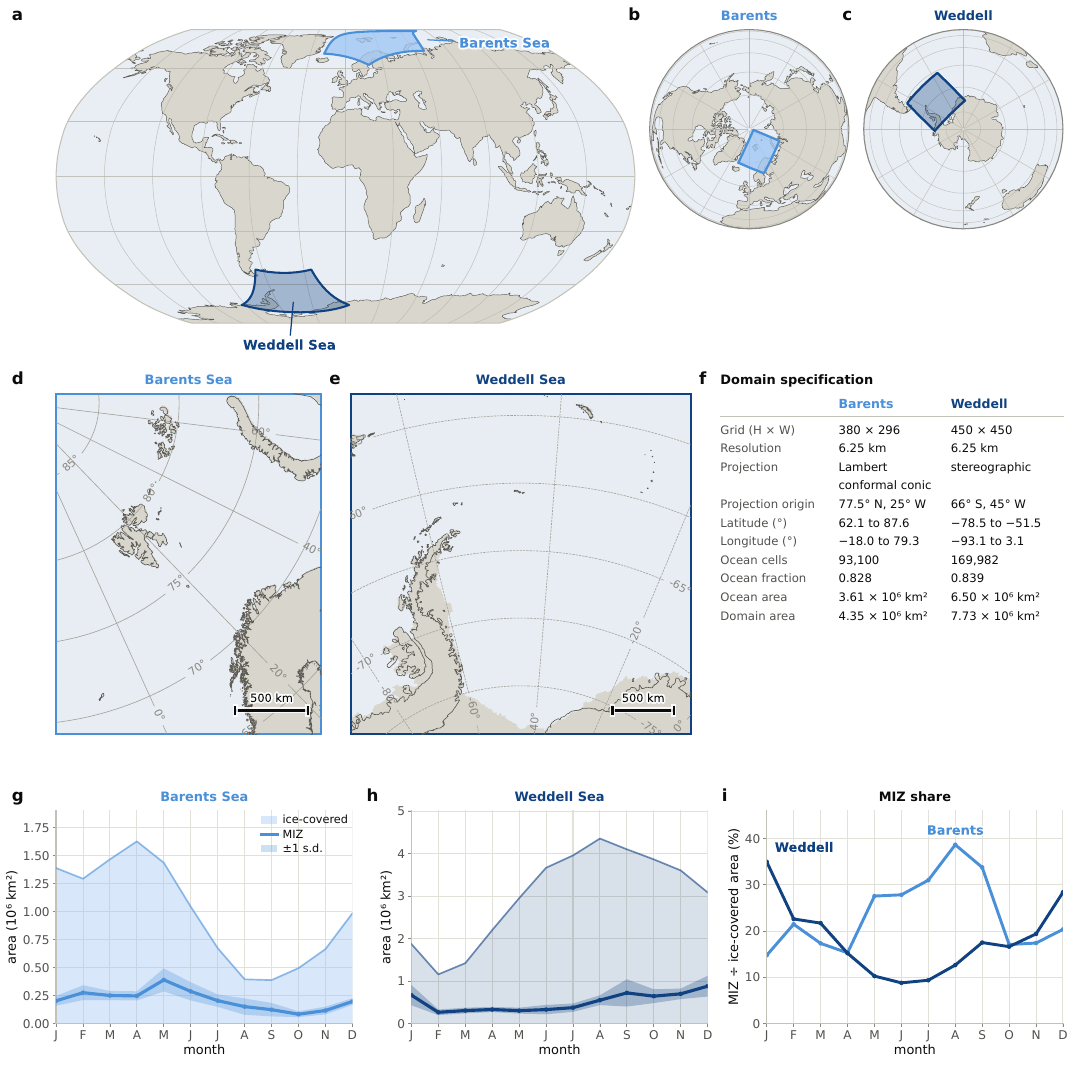}
    \caption{
Model domains. \textbf{a}, Nilas domains on a Robinson projection. \textbf{b}, \textbf{c} Nilas domains in polar stereographic view. \textbf{d}, \textbf{e}, Nilas domains in detail, with land and ice sheet mask. Coastlines from Natural Earth 10 m; graticule every 5\textdegree\, latitude and 20\textdegree\, longitude; scale bars show 500 km of true ground distance. Note that the Gulf of Bothnia is excluded from the Barents domain, following the Barents-2.5 \cite{rohrs2023barents} model domain. \textbf{f}, Further information about each domain. Note that the Weddell domain has 1.8$\times$ the ocean area of the Barents domain. \textbf{g}, \textbf{h}, Monthly mean ice covered area (SIC $\geq$ 15\%) and marginal ice zone (MIZ; 15\% $\leq$ SIC $\leq$ 85\%) area from AMSR2 over the test period from 1 January 2024 to 31 December 2025. Shading includes $\pm$1 standard deviation of daily MIZ values within the month. Ice cover peaks in April (1.63 $\times$ 10$^6$ km$^2$) in the Barents region and August (4.35 $\times$ 10$^6$ km$^2$) in the Weddell region; the MIZ area peaks in May (0.39 $\times$ 10$^6$ km$^2$) and December (0.88 $\times$ 10$^6$ km$^2$), respectively. \textbf{i}, MIZ area as a percentage of ice-covered area. On average, the MIZ covers 5.9\% (Barents) and 7.8\% (Weddell) of ocean cells.
    }
    \label{fig:domains}
\end{figure}

\begin{figure}
    \centering
    \includegraphics[width=\linewidth]{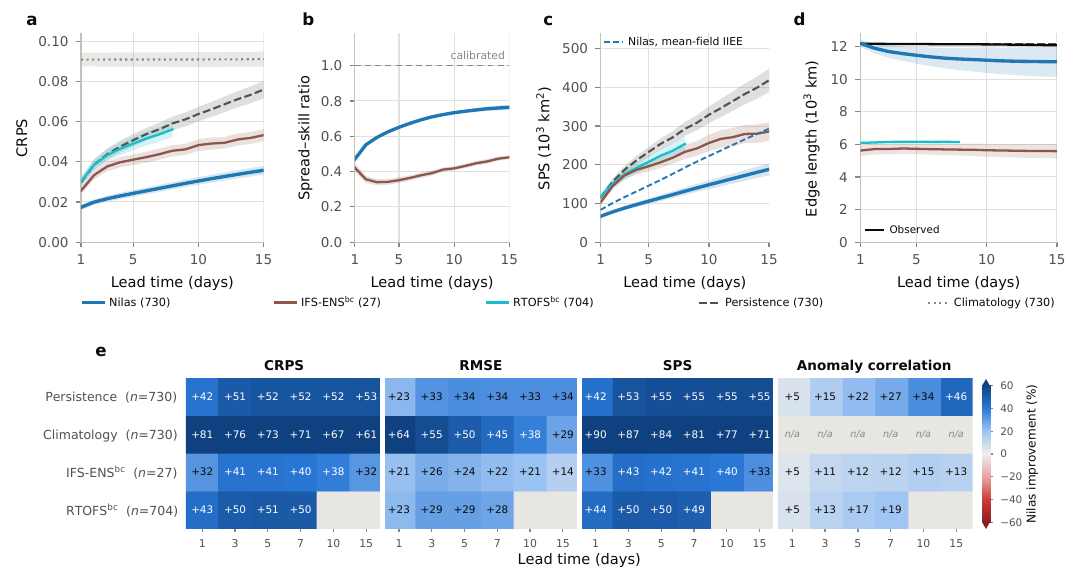}
    \caption{
    Forecast skill, calibration and realism in the Weddell Sea. \textbf{a}, Continuous ranked probability score (CRPS, fair estimator) against lead time for Nilas (16-member AIFS-ENS-forced ensemble), persistence, climatology, IFS-ENS, and RTOFS, over available dates ($n=730,\, 730,\, 27,\, 704$, respectively) in the test period (2024-01-01 to 2025-12-31). For deterministic forecasts, CRPS reduces to mean absolute error. Nilas improves on persistence by 42\% (day 1) to 53\% (day 15). \textbf{b}, Spread-skill ratio. A value of 1 denotes calibration. Nilas is underdispersive throughout, improving over lead time from 0.47 (day 1) to 0.76 (day 15), though better dispersed than IFS-ENS. \textbf{c}, Spatial probability score (SPS, fair estimator), the area-integrated Brier score for concentration of at least 15\%. For deterministic forecasts, SPS reduces to the integrated ice edge error (IIEE). Thin dashed line represents the IIEE of Nilas's ensemble-mean field. Climatology is too high to be shown (SPS approx. $6.5 \times 10^5  $km$^2$). 
    \textbf{d}, Ice edge length, forecast against observed. Nilas members retain 100\% of the observed length at day 1 and 92\% at day 15, whereas RTOFS retains 51--52\% (days 1--8) and IFS-ENS 42--47\% (days 1-15). RTOFS and IFS-ENS are shown as issued, without bias correction; bias correction imprints the observed field and artificially lengthens the forecast edge. Curves are means over individual members, not the edge of the ensemble mean. Shading represents $\pm1$ standard deviation across members.
    \textbf{e}, Percentage improvement of Nilas over each baseline by metric and lead. Each row is computed on the initialisations both share. Anomaly correlation is undefined for climatology. The regional Arctic products (AICE, neXtSIM-F, Barents-2.5) do not cover the Weddell Sea; IFS-ENS and RTOFS are global. Climatology is omitted from c and d (its SPS is about twice every other product's; its edge is a 21-year mean contour) and appears in e.
    }
    \label{fig:scorecard-weddell}
\end{figure}

\begin{figure}
    \centering
    \includegraphics[width=\linewidth]{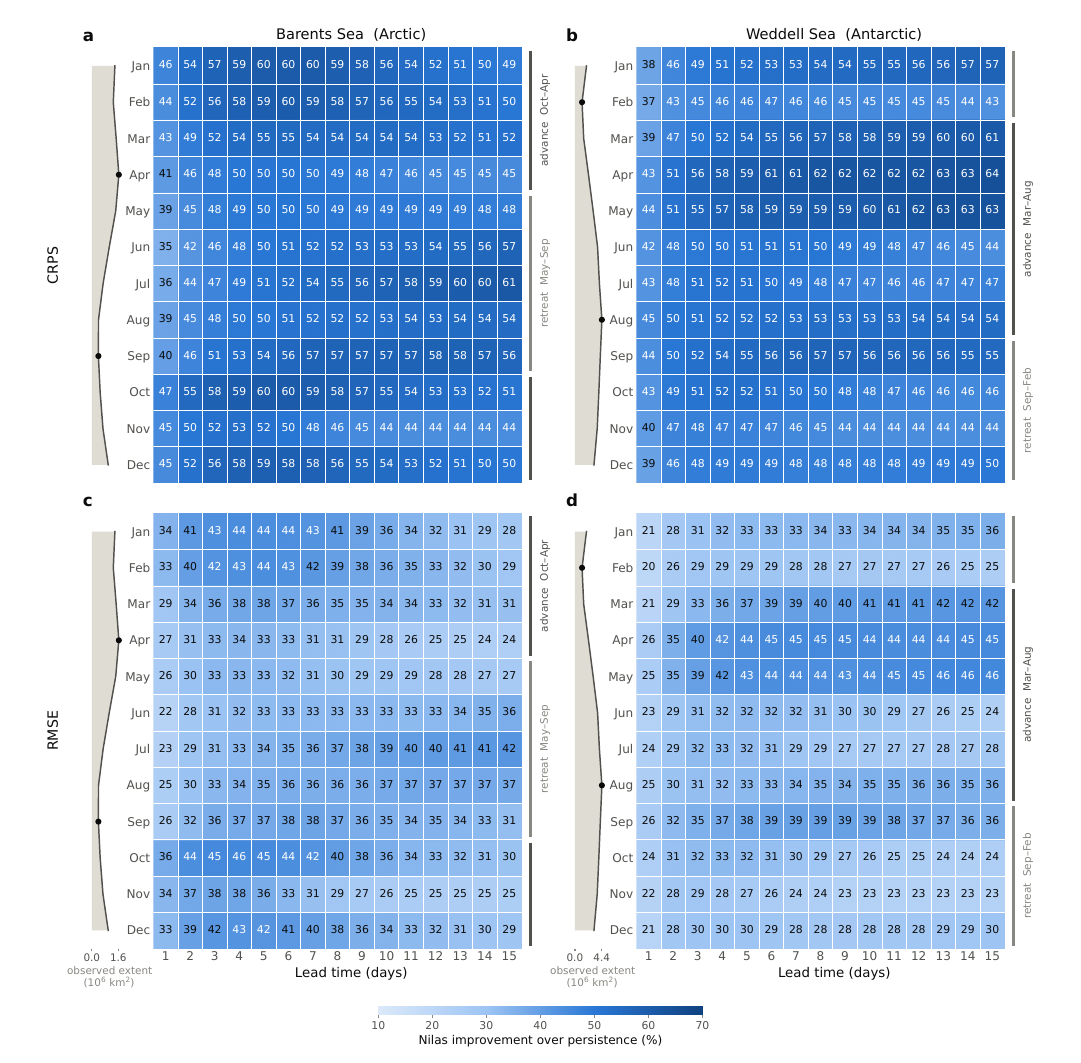}
    \caption{
    Seasonal stratification of forecast skill. \textbf{a}-\textbf{d}, Percentage improvement of Nilas (16-member AIFS-ENS-forced ensemble) over persistence, by month of initialisation and lead time, for CRPS (\textbf{a}, \textbf{b}) and ensemble-mean RMSE (\textbf{c}, \textbf{d}) in the Barents (\textbf{a}, \textbf{c}) and Weddell (\textbf{b}, \textbf{d}) regions, over $n=730$ matched issue dates 2024-01-01 to 2025-12-31. Each cell is labelled with its improvement; colour spans 10–70\%. Side profiles show observed monthly mean $\geq$15\% concentration ice extent; brackets mark advance and retreat months, in opposite phase between the hemispheres. Note that melt-season months (May–Aug, Barents; Dec–Feb, Weddell) carry retrieval as well as model error; AMSR2 ASI passive microwave-derived concentration is least reliable under surface melt.
    }
    \label{fig:seasonal}
\end{figure}

\begin{figure}
    \centering
    \includegraphics[width=\linewidth]{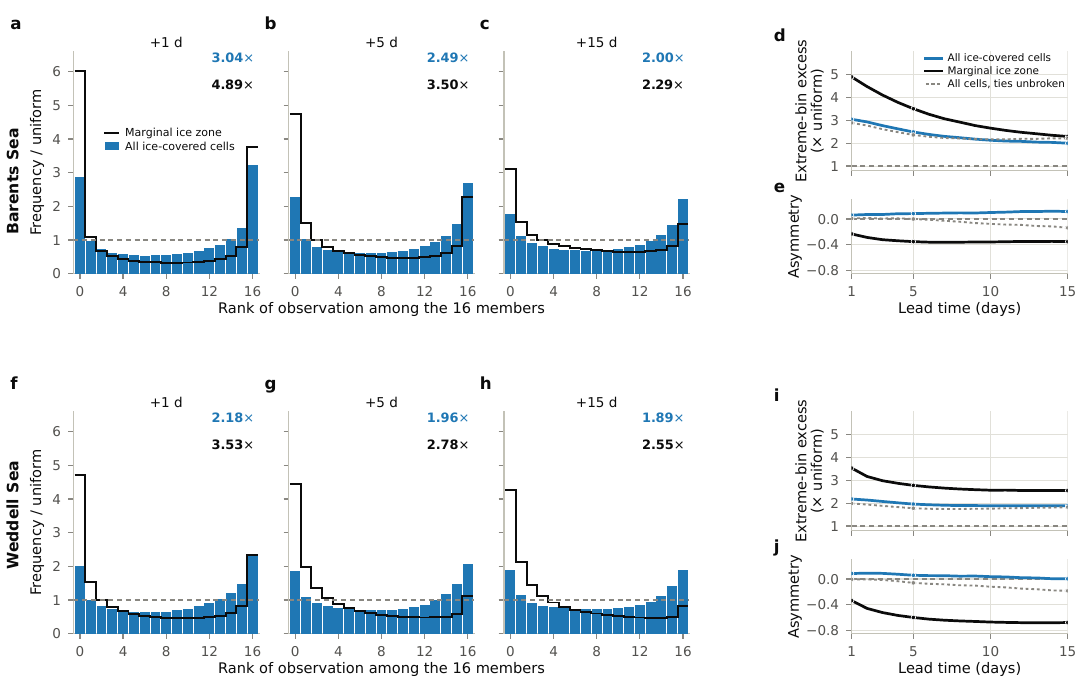}
    \caption{
Ensemble calibration, and its dependence on the marginal ice zone. \textbf{a}-\textbf{c}, Rank histograms of the 16-member Nilas ensemble in the Barents region at leads of 1, 5 and 15 days, over $n=730$ initialisations (2024-01-01 to 2025-12-31). Bars show all ice-covered cells (observed or ensemble-mean concentration $\geq 15\%$). Black outlines show the same histogram restricted to the marginal ice zone, defined by the region with observed sea ice concentration between 15 and 85\%. Counts are normalised so 1.0 (dashed) is the calibrated expectation. Numbers give the extreme-bin excess, the mean population of the two outermost bins. \textbf{d}, Extreme-bin excess against lead. \textbf{e}, Extreme-bin asymmetry, defined by $(n_{\mathrm{top}} - n_{\mathrm{bottom}})/(n_{\mathrm{top}} + n_{\mathrm{bottom}})$, zero for an under-dispersive but unbiased ensemble. \textbf{f}-\textbf{j}, As a-e, in the Weddell Sea. Over the whole domain the histograms are U-shaped and close to symmetric at every lead: the ensemble is under-dispersive, not biased. The U is deeper in the marginal ice zone at every lead in both hemispheres: 4.89$\times$ against 3.04$\times$ at day 1 in the Barents region, 3.53$\times$ against 2.18$\times$ in the Weddell. Ranks are computed with ties broken at random; grey dotted lines show the unbroken convention, whose apparent long-lead skew is a tie artefact. 
}
    \label{fig:rankhist}
\end{figure}

\begin{figure}
    \centering
    \includegraphics[width=\linewidth]{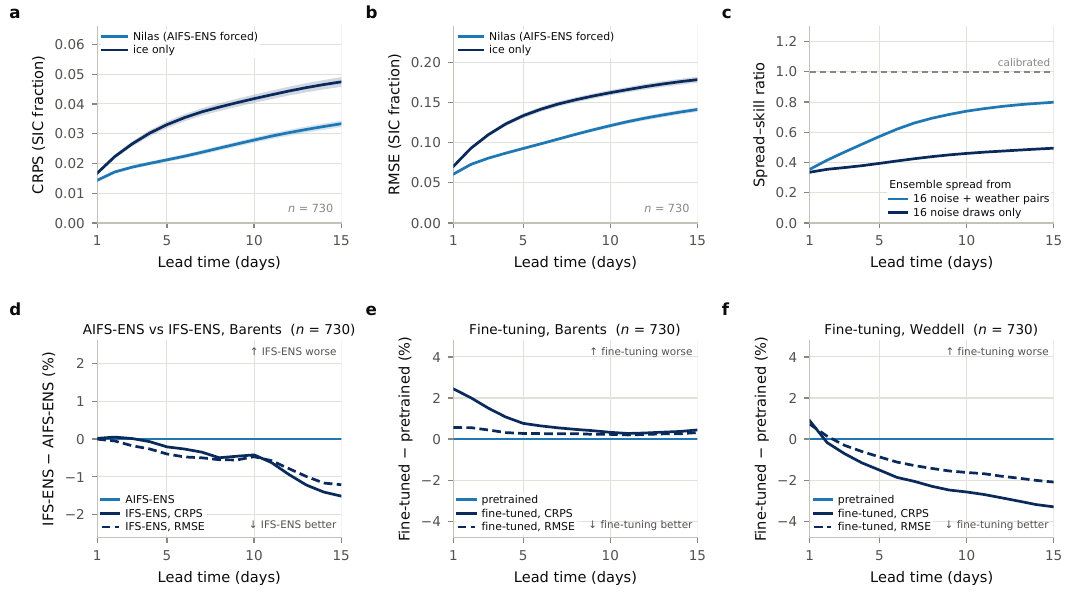}
    \caption{
    Ablations: meteorological forcing, forcing source and fine-tuning. Comparisons are paired on initialisation date and lead; $n$ is the paired count. Blue is the pretrained, met-forced Nilas in every panel and navy the ablated arm; line style distinguishes CRPS (solid) from RMSE (dashed). \textbf{a}, \textbf{b} CRPS and RMSE against lead, with and without meteorological forcing (Barents Sea, $n=730$). Shading represents the 95\% bootstrap confidence interval, treating issue dates as independent. Forcing lowers CRPS by up to 37\% (day 6) and RMSE by up to 31\% (day 5). \textbf{c}, Spread–skill ratio. The ice-only model only sources stochasticity from its initial flow matching noise vector; the met-forced model additionally incorporates stochasticity from its 16 AIFS-ENS members. \textbf{d}, Nilas run with IFS-Ens forcing compared to Nilas run with AIFS-ENS forcing in the Barents region. \textbf{e}, \textbf{f}, Effect of finetuning on HRES-fc0 analysis forcing compared to the ERA5-only pretrained model, in the Barents (e) and Weddell (f) regions, on a common axis. The paper uses the pretrained model throughout.
    }
    \label{fig:ablations}
\end{figure}

\begin{figure}
    \centering
    \includegraphics[width=\linewidth]{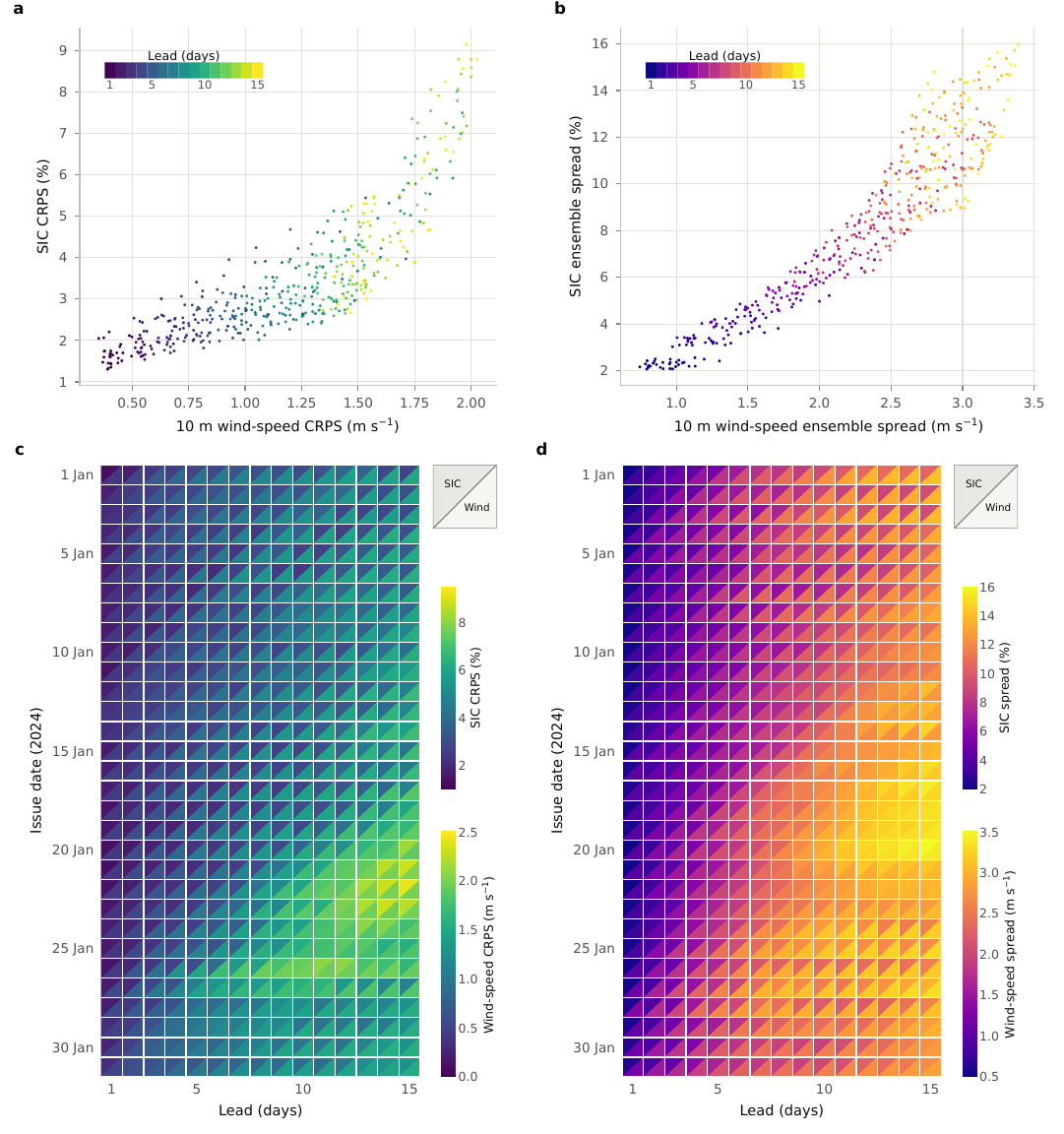}
    \caption{
    Weather forecast error and uncertainty propagate into sea ice forecasts. Across all panels: Barents Sea, base model forced by AIFS-ENS, 31 forecasts issued 1–31 January 2024 (16 members, leads 1–15 days). Weather is verified against HRES-fc0, sea ice concentration (SIC) against AMSR2, both over the Barents scoring domain. \textbf{a} SIC CRPS against 10 m wind speed CRPS averaged from issue to each valid time, since SIC error at a given lead integrates all forcing error up to that point. One point per forecast and lead, coloured by lead. \textbf{b}, as a for ensemble spread (spread is accumulated as the root-mean-square). \textbf{c}, 10 m wind speed CRPS and SIC error resolved by issue date (row) and lead (column). The upper-left triangle of each cell shows SIC and the lower-right shows wind speed, each on its own colour scale. Triangle edges lie along lines of constant valid date. \textbf{d}, as c for ensemble spread. CRPS is the fair estimator.
    }
    \label{fig:wx}
\end{figure}

\begin{figure}
    \centering
    \includegraphics[width=\linewidth]{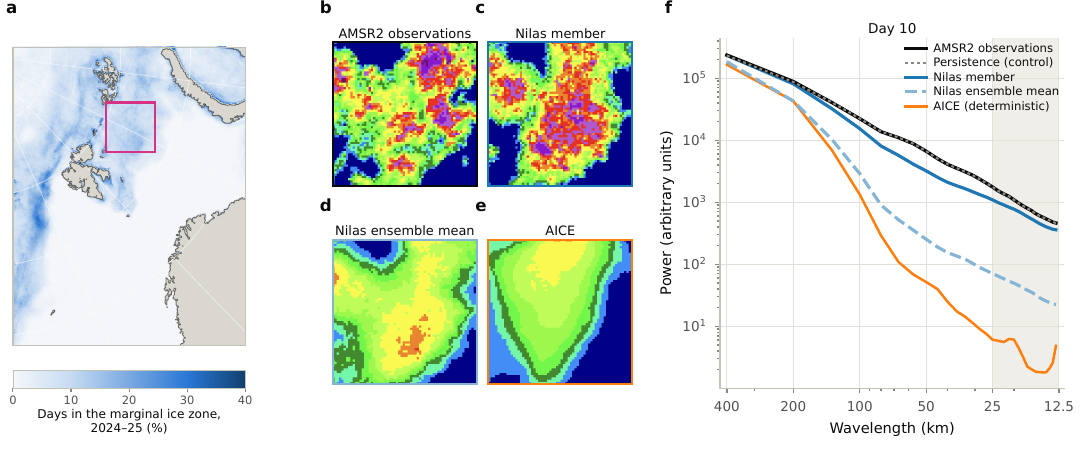}
    \caption{
    Isotropic power spectra of forecast and observed sea ice concentration. Computed over all 730 initialisations with no subsampling, on a $400 \times 400$ km window at 78.1\textdegree N, 41.3\textdegree E between Svalbard, Franz Josef Land and Novaya Zemlya. The window contains no land cells and no missing AMSR2 retrievals; neither the land mask nor retrieval gaps contaminate the estimate. \textbf{a}, Location of the window (magenta box) in the northern Barents Sea, between Svalbard (west), Franz Josef Land (north-east) and Novaya Zemlya (south-east), over days in the marginal ice zone. \textbf{b}-\textbf{e}, Fields at day 10 (issued 27 May 2024, valid 5 June 2024): AMSR2 observations, one Nilas member, the Nilas ensemble mean, and AICE. \textbf{f}, Power against wavelength at day 10 for each product, against the observed spectrum. Shading shows the 5th–95th percentile across members; the grey band highlights small scales at wavelengths between 12.5-25 km. Persistence, a real observed field passed through the identical crop, window and estimator, lies on the observed curve, within 1\% of observed small-scale power at every lead. Day 10 is representative: at every lead from 1 to 15 days, Nilas members retain 0.67–0.82 of observed 12.5–25 km power, the ensemble mean falls from 0.35 at day 1 to 0.044–0.048 from day 5 onward, and AICE retains only 0.004–0.02 (days 1–10).
    }
    \label{fig:spectra}
\end{figure}

\begin{figure}
    \centering
    \includegraphics[width=\linewidth]{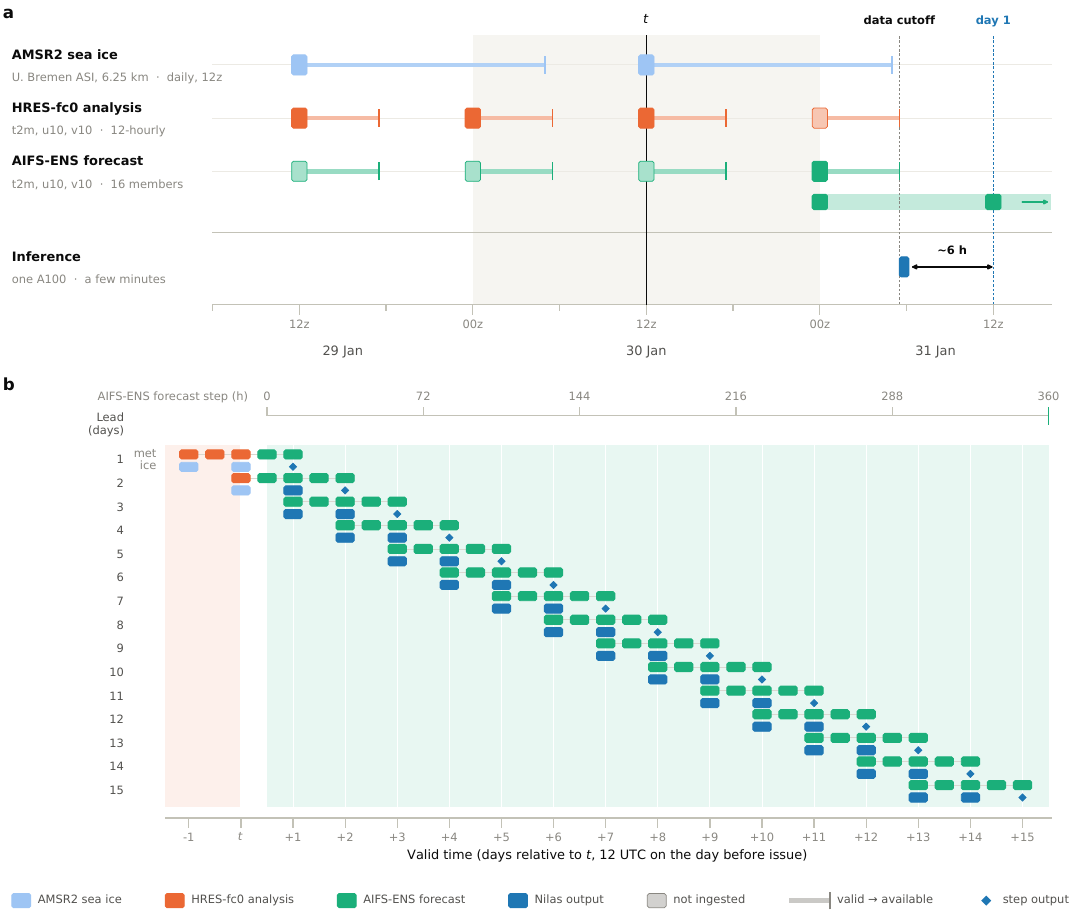}
    \caption{
    Operational production timeline. \textbf{a}, Wall-clock time around one forecast issued on day $d$. Times are relative to $t$, 12 UTC on $d-1$: the nominal valid time of the last AMSR2 field (the calendar date is illustrative). Each input is drawn at its valid time, with a bar running to the time it becomes available. Filled marks are ingested; pale marks are available but not used. Of the AIFS-ENS cycles, only the one initialised at 00 UTC on $d$ ($t+12$\,h) is used. Its forecast steps (lower AIFS-ENS row) run 12-hourly to $+360$\,h and continue into panel~b. Static fields (climatology, land mask, day of year) are already on disk and are not shown. The AMSR2 field valid at $t$ (in fact a daily average with nominal valid time 12 UTC) and the chosen AIFS-ENS cycle arrive together at about $t+18$\,h. This data cutoff bounds the cycle; inference (15 days, 16 members, 20 Heun steps per day) takes a few minutes on a single A100, so the day-1 forecast is ready about 6\,h before its valid time, 12 UTC on $d$ ($t+24$\,h) (blue line). \textbf{b}, Inputs to each of the 15 autoregressive steps (rows, by lead). For each step, the upper lane shows the meteorological window and the lower lane the two sea ice channels. The diamond is that step's output, and the arrow shows it becoming the next step's sea ice input. The meteorological window is $[s-24\,\mathrm{h},\,s+24\,\mathrm{h}]$ at 12-hourly spacing around each step's own reference time $s$, 12 UTC on the day before that step's valid day. HRES-fc0 analysis (shaded orange) covers three of the five timesteps at day 1 and one at day 2. A single AIFS-ENS cycle (shaded green; top axis, forecast step, ending at its last step, $+360$\,h) covers every timestep after that; the rollout's last step needs AIFS-ENS at $+348$\,h. Sea ice  transitions from AMSR2 to the model's own previous output within two steps. The cycle repeats daily: a new 15-day, 16-member ensemble is issued every 24\,h. Dissemination latencies (AMSR2 18\,h, ECMWF 6\,h) are stated assumptions.
    }
    \label{fig:timeline}
\end{figure}

\end{appendices}

\clearpage

\bibliography{sn-bibliography}%

\end{document}